\documentclass[aps,prb,superscriptaddress,twocolumn]{revtex4-2}
\usepackage{amsfonts, amssymb, amsmath, amsthm, dsfont, graphicx}
\usepackage{mathrsfs}
\usepackage{mathtools}
\usepackage{subfigure}
\usepackage{multirow}
\usepackage{dcolumn}
\usepackage{bm}
\usepackage{color}
\usepackage{braket}
\usepackage[usenames,dvipsnames]{xcolor}
\usepackage[all]{xy}
\usepackage[normalem]{ulem}
\usepackage{comment}
\usepackage{environ}
\usepackage{tikz}

\usepackage{array}

\def\bs#1{\boldsymbol{#1}}
\newcommand{\cA}{\bm{\mathsf{A}}}

\renewcommand{\bf}[1]{\textnormal{\textbf{#1}}}
\newcommand{\BZ}{\mathrm{BZ}}

\definecolor{Nathanblue}{rgb}{0.,0.24,0.51}

\newcommand{\blue}{\color{Nathanblue}}

\definecolor{RED}{rgb}{1,0,0}

\usepackage[colorlinks=true,allcolors=blue]{hyperref}

\newif\ifSM

\SMtrue

\ifSM
\NewEnviron{supplementalMaterials}{%

	\setcounter{figure}{0}
	\setcounter{equation}{0}
	\setcounter{table}{0}
	\setcounter{page}{1}
	\BODY
	\clearpage
}
\else
\excludecomment{supplementalMaterials}
\fi

\makeatletter
\def\maketitle{
	\@author@finish
	\title@column\titleblock@produce
	\suppressfloats[t]}
\makeatother

\begin{document}

\title{{\blue Quantum geometry from non-Hermitian gauge fields: \\ A St\v{r}eda-type relation for the quantum metric}}


\author{Nathan Goldman}
\email{nathan.goldman@lkb.ens.fr}
\affiliation{Laboratoire Kastler Brossel, Coll\`ege de France, CNRS, ENS-Universit\'e PSL,
Sorbonne Universit\'e, 11 Place Marcelin Berthelot, 75005 Paris, France
}
\affiliation{International Solvay Institutes, 1050 Brussels, Belgium}
\affiliation{Center for Nonlinear Phenomena and Complex Systems, Universit\'e Libre de Bruxelles, CP 231, Campus Plaine, B-1050 Brussels, Belgium}

\author{Baptiste Bermond}
\email{baptiste.bermond@lkb.ens.fr}
\affiliation{Laboratoire Kastler Brossel, Coll\`ege de France, CNRS, ENS-Universit\'e PSL,
Sorbonne Universit\'e, 11 Place Marcelin Berthelot, 75005 Paris, France
}
\date{\today}

\begin{abstract}
The St\v{r}eda formula reveals the Chern number of a two-dimensional insulator through the static response of its density to a magnetic field. We show that the quantum metric, the symmetric counterpart of the Berry curvature, is revealed in a similar manner by an imaginary vector potential $\bs\kappa$, which can be realized through nonreciprocal hoppings:~a non-Hermitian perturbation. The local density responds as $\delta n\!=\!-2\bar g_{ab}\,\partial_a\kappa^b$, a St\v{r}eda-type relation for the many-body quantum metric $\bar g_{ab}$. Like Laughlin's argument for the quantized Hall response, this relation derives from the polarization response to a uniform gauge field, $\partial P^a/\partial\kappa^b\!=\!2\bar g_{ab}$, the key difference being that the gauge field is now imaginary. These relations and their real counterparts follow from a unified linear-response framework, in which real and imaginary vector potentials select the antisymmetric and symmetric parts of the quantum geometric tensor. They hold exactly for interacting systems, and connect to the frequency-integrated optical conductivity. Since a curl-free imaginary gauge field leaves the spectrum unchanged, its effect is only revealed by the right ground state of the non-Hermitian Hamiltonian, which we show can be prepared by an adiabatic ramp of the field. Our results establish non-Hermitian gauge fields as a universal framework to probe static geometric responses, complementary to topological responses.
\end{abstract}

\maketitle

\textit{Introduction.}---The St\v{r}eda formula~\cite{Streda_1982} is a cornerstone in the characterization of topological matter. It relates the Chern number $C$ of a two-dimensional insulator~\cite{TKNN_1982}, i.e.~the integral of the Berry curvature over the Brillouin zone, to the change of its particle density $n$ under a magnetic field $B$, at fixed chemical potential $\mu$,
\begin{equation}
\frac{\partial n}{\partial B}\bigg\vert_{\mu}=\frac{C}{2\pi} ,\label{eq_streda}
\end{equation}
where we set $e\!=\!\hbar\!=\!1$. By expressing a topological invariant as an equilibrium response, this relation underlies the detection of Chern insulators and fractional quantum Hall states, both in materials~\cite{Dean_2013,Spanton_2018,Xie_2021,Cai_2023,Park_2023,Lu_2024} and in quantum-engineered systems, such as ultracold atoms~\cite{Umucalilar_2008,Repellin_2020,Leonard_2023} and circuit QED~\cite{Wang_2024}.

The St\v{r}eda formula is one of several equivalent manifestations of the Hall response. Written in terms of the polarization $\bs P$, the Hall response states that a uniform vector potential $\bs A$, i.e.~a twist of the boundary conditions, shifts the polarization, $\delta P^a\!=\!\bar\Omega_{ab}A^b$, by an amount set by the integrated Berry curvature $\bar\Omega_{ab}$; this is the content of Laughlin's flux-insertion argument~\cite{Laughlin_1981} and, in one dimension, of the Thouless pump~\cite{Thouless_1983,KingSmith_1993,Xiao_2010}. For a vector potential that varies slowly in space, this relation holds locally, $\delta P^a(\bs r)\!=\!\bar\Omega_{ab}A^b(\bs r)$, and charge conservation, $\delta n\!=\!-\bs\nabla\cdot\delta\bs P$, turns it into a density change set by $\bs\nabla\times\bs A\!=\!\boldsymbol{B}$: this is the St\v{r}eda formula in Eq.~\eqref{eq_streda}. These standard relations probe the antisymmetric part of the quantum geometric tensor, i.e.~the Berry curvature.

The symmetric part of the quantum geometric tensor, the quantum metric $g_{ab}(\bs k)$~\cite{Provost_1980}, measures the distance between neighboring Bloch states. Integrated over the Brillouin zone, it yields the quantum weight~\cite{Onishi_2025}, which governs the localization of insulating ground states~\cite{Resta_1999,Souza_2000,Marzari_1997} and their long-wavelength fluctuations. It also enters topological bounds involving the Chern number~\cite{Roy_2014,OzawaMera_2021,Mera_2022,Onishi_2024}, with consequences for quantum metrology~\cite{YuM_2024}, and it plays a central role in flat-band superfluidity~\cite{Peotta_2015}. The quantum metric has been accessed through dynamical probes, namely, excitation rates under periodic driving~\cite{Tran_2017,Ozawa_2018}, as implemented in ultracold atoms~\cite{Asteria_2019}, superconducting qubits~\cite{Tan_2019}, and spin qubits in diamond~\cite{Yu_2020,Chen_2022}; related nonequilibrium probes were also proposed for Josephson junctions~\cite{Klees_2020} and gapless systems~\cite{Lapierre_2025}. In materials, the quantum geometric tensor has been revealed by circular dichroism and photoemission~\cite{Beaulieu_2024,Kang_2025,Yu_2024}. Overall, these approaches are dynamical, relying on transitions induced by a time-dependent perturbation~\cite{Tran_2017,Ozawa_2018}. This raises a natural question: is there a St\v{r}eda-type relation for the quantum metric, namely, a static field whose equilibrium response directly reveals the metric, as the density response to a magnetic field reveals the Chern number [Eq.~\eqref{eq_streda}]?

For Hermitian perturbations, the answer is negative. Indeed, the static response of an observable $\hat O$ to a perturbation $\lambda\hat F$ reads~\cite{SupMat}
\begin{equation}
\frac{\partial\langle\hat O\rangle}{\partial\lambda}=2\,{\rm Re}\sum_{n\neq0}\frac{\langle0\vert\hat O\vert n\rangle\langle n\vert\hat F\vert0\rangle}{E_0-E_n} ,\label{eq_lehmann}
\end{equation}
where $\{ \vert n\rangle\}$ denote the eigenstates of the Hamiltonian, with energies $E_n$. Importantly, each excited-state contribution is weighted by the factor $1/(E_n-E_0)$. In contrast, the many-body quantum metric is the \emph{unweighted} sum 
\begin{equation*}
\bar g_{ab}=\frac1{N_c}{\rm Re}\sum_{n\neq0}\langle0\vert\hat X^a\vert n\rangle\langle n\vert\hat X^b\vert0\rangle ,
\end{equation*}
and thus corresponds to the equal-time fluctuations of the total position $\hat{\bs X}\!=\!\sum_j\hat{\bs r}_j$~\cite{Resta_1999,Souza_2000,Ozawa_2019}.

In this work, we show that a static \emph{imaginary} vector potential provides the missing relations. Writing the complex vector potential as $\cA\!=\!\bs A-i\bs\kappa$, with $\bs A$ and $\bs\kappa$ real, the imaginary part multiplies the hopping amplitudes by real factors instead of phases, as in the Hatano-Nelson model~\cite{Hatano_1996}, and renders the perturbed Hamiltonian non-Hermitian~\cite{Bergholtz_2021}. Our main results can be summarized, together with their counterparts for a real vector potential, in the following unified form:
\begin{align}
\frac{\partial P^a}{\partial A^b}&=\bar\Omega_{ab} ,&\frac{\partial P^a_R}{\partial\kappa^b}&=2\,\bar g_{ab} ,\label{eq_key}\\
\delta n&=-\bar\Omega_{ab}\,\partial_aA^b ,&\delta n_R&=-2\,\bar g_{ab}\,\partial_a\kappa^b ,\label{eq_localpair}
\end{align}
where $a,b\in\{x,y\}$. In the right column, both the polarization $P^a_R$ and the density $n_R$ are evaluated in the right ground state ($R$) of a non-Hermitian Hamiltonian.

The left column recalls the polarization response to a uniform vector potential, $\partial P^x/\partial A^y\!=\!-\sigma_H$, and the local St\v{r}eda formula in Eq.~\eqref{eq_streda}.  The right column presents their imaginary counterparts, with the St\v{r}eda-type relation for the quantum metric displayed in Eq.~\eqref{eq_localpair}. Within each column, the two relations are connected by charge conservation:~in the imaginary case, the polarization response holds locally, $\delta P^a_R(\bs r)\!=\!2\bar g_{ab}\kappa^b(\bs r)$, and $\delta n\!=\!-\bs\nabla\cdot\delta\bs P$ gives the local density response in Eq.~\eqref{eq_localpair}. 

As we elaborate below, the two cases differ by a factor $i$ in the coupling of the vector potential to the current, which selects either the antisymmetric ($\bar\Omega_{ab}$) or the symmetric ($\bar g_{ab}$) part of the quantum geometric tensor. As a consequence, the density responds only to the antisymmetric part of $\partial_aA^b$, i.e.~the magnetic field [Eq.~\eqref{eq_streda}], and to the symmetric part of $\partial_a\kappa^b$ [Eq.~\eqref{eq_localpair}].
Moreover, in contrast with the St\v{r}eda formula, which requires a finite magnetic field, the imaginary response exists in any dimension. The geometric quantities entering Eqs.~\eqref{eq_key}--\eqref{eq_localpair} characterize the many-body state:~for a filled band, they are integrated over the Brillouin zone; in correlated systems, they are the Berry curvature and quantum metric of the many-body ground state defined over the space of boundary conditions~\cite{Niu_1985,Souza_2000,Ozawa_2019,Faugno_2026}. Our relations therefore apply to correlated systems.

Imaginary gauge fields were introduced to define localization lengths in disordered systems~\cite{Hatano_1996,Heussen_2021}; their two-dimensional generalization, including imaginary magnetic fields, was recently studied in Ref.~\cite{Ozawa_2024}. More generally, the response of Hermitian systems to non-Hermitian perturbations gives access to unequal-time anticommutators~\cite{Pan_2020,Geier_2022}. Quantum geometry also governs the coherence of lasing in non-Hermitian flat bands~\cite{Amelio_2024}, and the quantum geometry of non-Hermitian bands was studied in Ref.~\cite{Behrends_2025}. Here, the imaginary gauge field is instead used as a static probe of the quantum geometry of a \emph{Hermitian} ground state. The key observation is the following:~while pure-gauge potentials are invisible in Hermitian systems, an imaginary pure gauge acts as a non-unitary similarity transformation, which leaves the spectrum unchanged, but whose effect is revealed by the right eigenstates, i.e.~the states prepared by the non-Hermitian evolution. This viewpoint suggests a systematic route to geometric responses:~just as real gauge fields reveal the antisymmetric part of the quantum geometric tensor, non-Hermitian gauge fields give access to its symmetric part through static probes.

\textit{The non-Hermitian probe.}---We consider fermions on a two-dimensional lattice, filling one band with Bloch projector $\mathcal P(\bs k)$; we set the lattice spacing as the unit of length. The quantum metric is $g_{ab}(\bs k)\!=\!\tfrac12{\rm tr}(\partial_a\mathcal P\,\partial_b\mathcal P)$, and its integral defines the many-body quantum metric,
\begin{equation}
\bar g_{ab}=\int_{\BZ}\frac{{\rm d}^2k}{(2\pi)^2}\,g_{ab}(\bs k) .\label{eq_gbar}
\end{equation}
The vector potential enters through the Peierls factor $e^{i\int_{\bs r}^{\bs r'}\cA\cdot{\rm d}\bs l}$ on the hopping from $\bs r$ to $\bs r'$. For a purely imaginary vector potential, $\cA\!=\!-i\bs\kappa$, the hopping acquires the real factor $e^{\int_{\bs r}^{\bs r'}\bs\kappa\cdot{\rm d}\bs l}$, so that hopping along $\bs\kappa$ is enhanced and hopping against it is suppressed. We first consider curl-free fields, $\bs\kappa\!=\!\lambda \bs\nabla w$, with $w(\bs r)$ a real function and $\lambda$ the field strength. The line integral is then path independent, and the hoppings become
\begin{equation}
\hat c^{\dagger}_{\bs r'}\hat c_{\bs r}\ \longrightarrow\ e^{\lambda[w(\bs r')-w(\bs r)]}\,\hat c^{\dagger}_{\bs r'}\hat c_{\bs r} .\label{eq_hop}
\end{equation}
We introduce the observable $\hat N_w\!=\!\sum_{\bs r}w(\bs r)\hat n_{\bs r}$, denoted as ``weighted" particle number. For $w\!=\!x^b$, the imaginary gauge field is uniform, $\bs\kappa\!=\!\lambda\hat{\bs e}_b$, and $\hat N_w\!=\!\hat X^b$, so that $\langle\hat N_w\rangle_R\!=\!N_cP^b_R$, with $P^b_R$ the polarization of the right ground state and $N_c$ the number of unit cells. In a finite sample, a field acting on the edges picks up a contribution from the edge states, which is not set by the bulk metric; we therefore take $w$ to be a smooth function localized in the bulk, such as a Gaussian, $w\!=\!e^{-r^2/2\sigma^2}$:~the field $\bs\kappa\!=\!\lambda\bs\nabla w$ is then confined to a bulk region of size $\sigma$, and vanishes near the edges.

The non-Hermitian Hamiltonian $\hat H_\lambda$ has distinct right and left eigenvectors, $\hat H_\lambda\vert R_n\rangle\!=\!E_n\vert R_n\rangle$ and $\langle L_n\vert\hat H_\lambda\!=\!E_n\langle L_n\vert$. The right eigenvectors are the states propagated by the Schr\"odinger equation, $e^{-i\hat H_\lambda t}\vert R_n\rangle\!=\!e^{-iE_nt}\vert R_n\rangle$. We call right ground state $\vert\Psi_R\rangle$ the Slater determinant of the single-particle right eigenvectors of the filled band, and consider the ordinary expectation value in this state,
\begin{equation}
\langle\hat O\rangle_R=\frac{\langle\Psi_R\vert\hat O\vert\Psi_R\rangle}{\langle\Psi_R\vert\Psi_R\rangle} .\label{eq_right}
\end{equation}
This choice is essential:~a curl-free imaginary field leaves the spectrum unchanged, and the biorthogonal average $\langle L\vert\hat O\vert R\rangle$ does not depend on it~\cite{SupMat}, so that its effect is only revealed by the right ground state. Below, we derive a general response formula for the right ground state, which we relate to the quantum metric, and then apply it to three observables:~$\hat N_w$, the polarization, and the local density.

\textit{Response in the right ground state.}---Let $\hat H$ denote the Hermitian Hamiltonian in the absence of the field. Acting with the curl-free imaginary gauge field is then equivalent to a similarity transformation,
\begin{equation}
\hat H_\lambda=e^{\lambda\hat N_w}\,\hat H\,e^{-\lambda\hat N_w} .\label{eq_sim}
\end{equation}
Indeed, $e^{\lambda\hat N_w}\hat c^{\dagger}_{\bs r}e^{-\lambda\hat N_w}\!=\!e^{\lambda w(\bs r)}\hat c^{\dagger}_{\bs r}$ and $e^{\lambda\hat N_w}\hat c_{\bs r}e^{-\lambda\hat N_w}\!=\!e^{-\lambda w(\bs r)}\hat c_{\bs r}$, such that each hopping term acquires the factor of Eq.~\eqref{eq_hop}, whereas on-site terms and density-density interactions are unaffected. Consequently, the spectrum is unchanged, and the right eigenvectors are $\vert R_n\rangle\!=\!e^{\lambda\hat N_w}\vert n\rangle$, with $\vert n\rangle$ the eigenstates of $\hat H$. In particular, $\vert\Psi_R\rangle\!=\!e^{\lambda\hat N_w}\vert\Psi_0\rangle$, with $\vert\Psi_0\rangle\equiv\vert0\rangle$ the ground state of $\hat H$. For a real gauge field, $e^{\lambda\hat N_w}$ would be replaced by the unitary $e^{i\lambda\hat N_w}$, which does not affect the density: the response in Eq.~\eqref{eq_localpair} originates from the non-unitarity of the similarity transformation. Since $\lambda$ is real, Eq.~\eqref{eq_right} gives, for any observable $\hat O$ that commutes with $\hat N_w$,
\begin{equation}
\langle\hat O\rangle_R=\frac{\langle\Psi_0\vert\hat O\,e^{2\lambda\hat N_w}\vert\Psi_0\rangle}{\langle\Psi_0\vert e^{2\lambda\hat N_w}\vert\Psi_0\rangle} .\label{eq_tilt}
\end{equation}
Expanding to first order in $\lambda$ gives
\begin{equation}
\frac{\partial\langle\hat O\rangle_R}{\partial\lambda}\bigg\vert_{0}=2\,{\rm Cov}(\hat O,\hat N_w) ,\label{eq_cov}
\end{equation}
where ${\rm Cov}$ is the covariance in the Hermitian ground state. This result is exact, even for correlated ground states.

\textit{Covariance and the quantum metric.}---It remains to relate this covariance to the quantum metric. We consider the covariance of two weighted particle numbers, $\hat N_w$ and $\hat N_{w'}$. Since the ground state has a definite particle number, $\sum_{\bs r'}\langle\delta\hat n_{\bs r}\delta\hat n_{\bs r'}\rangle\!=\!0$, with $\delta\hat n\!=\!\hat n-\langle\hat n\rangle$, this covariance can be written in terms of differences of the weights~\cite{SupMat},
\begin{align}
{\rm Cov}(\hat N_w,\hat N_{w'})=&-\frac12\sum_{\bs r,\bs r'}\big[w(\bs r)-w(\bs r')\big]\notag\\
&\times\big[w'(\bs r)-w'(\bs r')\big]\,\langle\delta\hat n_{\bs r}\delta\hat n_{\bs r'}\rangle .\label{eq_vardiff}
\end{align}
When the length scale $\sigma$ over which the probe varies is large compared to the correlation length $\xi$, one can simplify the difference $w(\bs r)-w(\bs r')\simeq(\bs r-\bs r')\cdot\bs\nabla w$, and Eq.~\eqref{eq_vardiff} gives ${\rm Cov}(\hat N_w,\hat N_{w'})\simeq M_{ab}\int{\rm d}^2r\,\partial_aw\,\partial_bw'$, up to corrections of order $(\xi/\sigma)^2$, with
\begin{equation}
M_{ab}=-\frac12\sum_{\bs d}d^ad^b\,\langle\delta\hat n_{\bs 0}\,\delta\hat n_{\bs d}\rangle , \label{eq_moment}
\end{equation}
the second moment of the density correlations, $\bs d$ denoting the separation between unit cells; here we used translation invariance in the bulk. For a filled band, one obtains the identity $M_{ab}\!=\!\bar g_{ab}$~\cite{SupMat}. In correlated insulators, Eq.~\eqref{eq_moment} corresponds to the many-body quantum metric (quantum weight)~\cite{Onishi_2025}, which also sets the small-$q$ behavior of the static structure factor~\cite{SupMat}.

For $\hat O\!=\!\hat N_w$, the covariance in Eq.~\eqref{eq_cov} is the variance, and the above relations give
\begin{equation}
\frac{\partial\langle\hat N_w\rangle_R}{\partial\lambda}\bigg\vert_{0}=2\,{\rm Var}(\hat N_w)\simeq2\,\bar g_{ab}\int{\rm d}^2r\;\partial_aw\,\partial_bw .\label{eq_window}
\end{equation}
For a Gaussian probe of width $\sigma\!\gg\!\xi$, the right-hand side equals $\pi\,{\rm tr}\,\bar g$, independently of $\sigma$. Using elongated windows along different orientations then gives access to all the components of the quantum metric $\bar g_{ab}$~\cite{SupMat}.

\textit{Polarization response.}---We now use Eqs.~\eqref{eq_cov} and \eqref{eq_vardiff} to derive the polarization response, i.e.~the right column of Eq.~\eqref{eq_key}. We consider a uniform field along $b$, i.e.~$w\!=\!x^b$, and measure the polarization along $a$, $P^a_R\!=\!\langle\hat X^a\rangle_R/N_c$. Since $\hat X^a$ commutes with $\hat N_w\!=\!\hat X^b$, we can apply Eq.~\eqref{eq_cov} with $\hat O\!=\!\hat X^a$, which gives $\partial P^a_R/\partial\kappa^b\!=\!2\,{\rm Cov}(\hat X^a,\hat X^b)/N_c$. This covariance is Eq.~\eqref{eq_vardiff} with the linear weights $x^a$ and $x^b$, for which the gradient expansion is exact; in the bulk, the integral reduces to the number of unit cells, so that ${\rm Cov}(\hat X^a,\hat X^b)/N_c\!=\!M_{ab}\!=\!\bar g_{ab}$, a known identification~\cite{Resta_1999,Souza_2000,Ozawa_2018,Ozawa_2019}. Hence $\partial P^a_R/\partial\kappa^b\!=\!2\bar g_{ab}$, which is Eq.~\eqref{eq_key}. In a finite sample, edge contributions can be avoided by using a Gaussian probe.

\begin{figure}[tb]
\centering
\includegraphics[width=\columnwidth]{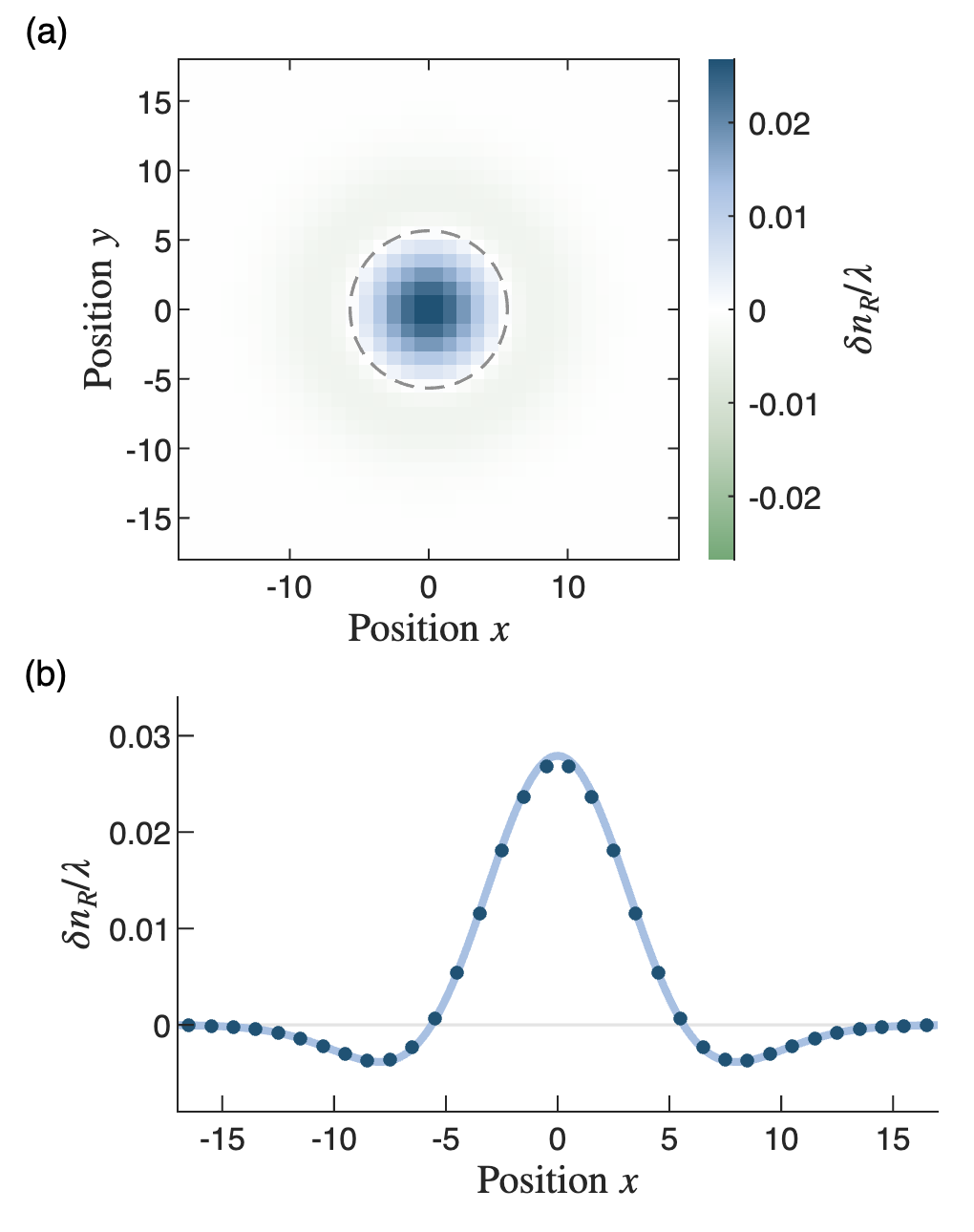}
\caption{Local density response of the right ground state. (a) Density change, $\delta n_R/\lambda$, in response to a curl-free imaginary gauge field, $\bs\kappa\!=\!\lambda\bs\nabla w$, with $w$ a Gaussian window of width $\sigma\!=\!4$. Calculations were performed on the QWZ model, with mass parameter $m\!=\!1$, on a $36\times36$ open lattice. The dashed circle, $r\!=\!\sqrt2\sigma$, marks the sign change of $\bs\nabla\cdot\bs\kappa$, which is the node of the response for the isotropic quantum metric of the model. (b) Cut through the center: lattice results (dark blue dots) compared with the St\v{r}eda-type relation, Eq.~\eqref{eq_localpair} (light blue line).}
\label{fig_local}
\end{figure}

\textit{Local density response.}---We now derive the local density response, i.e.~the right column of Eq.~\eqref{eq_localpair}. Applying Eq.~\eqref{eq_cov} to $\hat O\!=\!\hat n_{\bs r}$, which commutes with $\hat N_w$, the first-order change of the density is $\delta\langle\hat n_{\bs r}\rangle_R\!=\!2\lambda\sum_{\bs d}w(\bs r+\bs d)\langle\delta\hat n_{\bs 0}\delta\hat n_{\bs d}\rangle$, with $\bs r'\!=\!\bs r+\bs d$ as in Eq.~\eqref{eq_moment}. We now expand the slowly varying weight, $w(\bs r+\bs d)\!=\!w(\bs r)+d^a\partial_aw+\tfrac12d^ad^b\,\partial_a\partial_bw+\dots$ The zeroth-order term vanishes by particle-number conservation, $\sum_{\bs d}\langle\delta\hat n_{\bs 0}\delta\hat n_{\bs d}\rangle\!=\!0$, and the first-order term vanishes because the correlations are even in $\bs d$. The second-order term is set by the second moment of Eq.~\eqref{eq_moment}, $\sum_{\bs d}d^ad^b\langle\delta\hat n_{\bs 0}\delta\hat n_{\bs d}\rangle\!=\!-2M_{ab}$, so that
\begin{equation}
\delta\langle\hat n_{\bs r}\rangle_R\simeq-2\lambda M_{ab}\,\partial_a\partial_bw=-2\bar g_{ab}\,\partial_a\kappa^b ,\label{eq_dens}
\end{equation}
where we used $M_{ab}\!=\!\bar g_{ab}$ and $\kappa^b\!=\!\lambda\partial_bw$, and neglected corrections of order $(\xi/\sigma)^2$. This is the imaginary relation of Eq.~\eqref{eq_localpair}. For an isotropic metric, $\bar g_{ab}\!=\!\bar g_{xx}\delta_{ab}$, this reduces to $\delta n_R\!=\!-2\bar g_{xx}\bs\nabla\cdot\bs\kappa$. Equivalently, Eq.~\eqref{eq_dens} reads $\delta\langle\hat n_{\bs r}\rangle_R\!=\!-\partial_a\delta P^a_R$, with $\delta P^a_R(\bs r)\!=\!2\bar g_{ab}\kappa^b(\bs r)$:~this confirms that the uniform polarization response holds locally, and that the density response follows from it by charge conservation. 

A few remarks are in order. First, $\sum_{\bs r}\delta\langle\hat n_{\bs r}\rangle_R\!=\!0$: particles are simply redistributed by the perturbation. Second, right-state densities depend on the imaginary gauge: under $\bs\kappa\to\bs\kappa+\bs\nabla\phi$, the density changes by $-2\bar g_{ab}\partial_a\partial_b\phi$, a Laplacian in which $\bar g_{ab}$ plays the role of an (inverse) metric of space. Finally, the spatial profile of the density response is set by the probe, through $\partial_a\kappa^b$, while its amplitude, $\bar g_{ab}$, reflects the quantum geometry of the system:~it is the localization tensor~\cite{Resta_1999,Souza_2000}, and its trace is the gauge-invariant part of the Wannier spread~\cite{Marzari_1997}.

\textit{Numerical study.}---We validate these results on the Qi-Wu-Zhang (QWZ) model~\cite{Qi_2006}, $H(\bs k)\!=\!\sin k_x\,\sigma_x+\sin k_y\,\sigma_y+(m+\cos k_x+\cos k_y)\,\sigma_z$, and set $m\!=\!1$. This yields a Chern insulator with $\vert C\vert\!=\!1$, whose fourfold rotation symmetry imposes an isotropic metric, $\bar g_{xx}\!=\!\bar g_{yy}$ and $\bar g_{xy}\!=\!0$. We construct $\hat H_\lambda$ from the nonreciprocal hoppings, diagonalize it directly, and fill the right eigenvectors of the lower band.

Figure~\ref{fig_local} shows the local density response of the right ground state to a Gaussian window. Particles accumulate at the center and are depleted in a surrounding ring, the sign change occurring close to the circle where $\bs\nabla\cdot\bs\kappa$ vanishes [Fig.~\ref{fig_local}(a)]. The radial profile is accurately reproduced by the St\v{r}eda-type relation, Eq.~\eqref{eq_localpair} [Fig.~\ref{fig_local}(b)]. The total density change vanishes, as expected for a redistribution of particles.

\begin{figure}[t]
\centering
\includegraphics[width=\columnwidth]{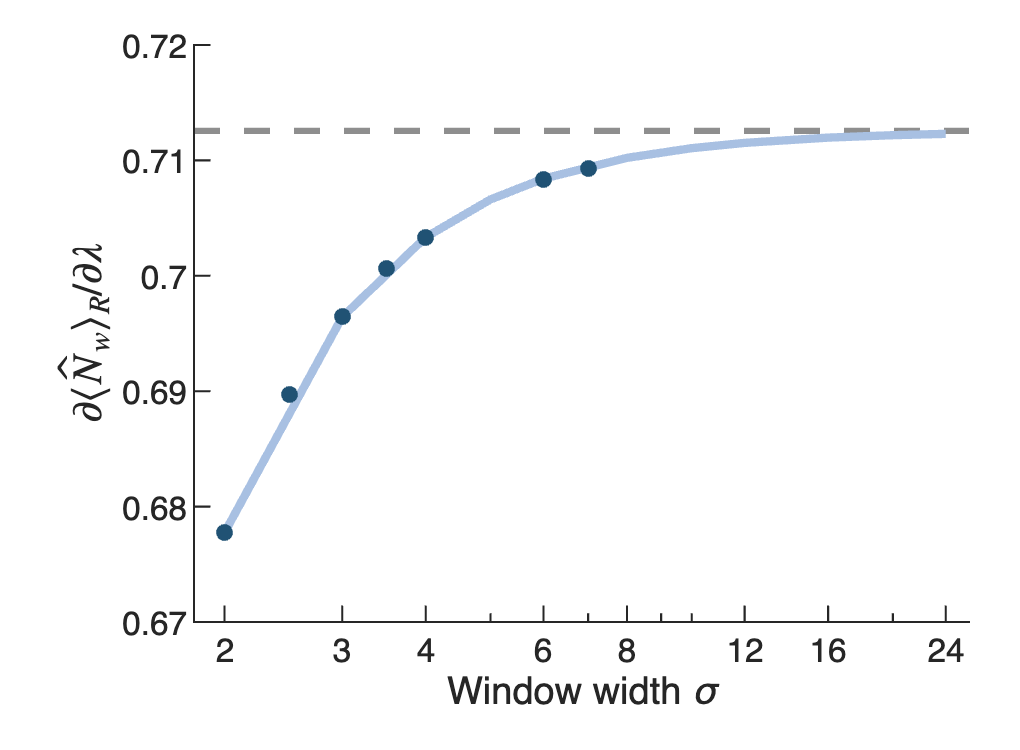}
\caption{Global static response of the right ground state to an imaginary gauge field $\bs\kappa\!=\!\lambda\bs\nabla w$, with $w$ a Gaussian window of width $\sigma$, for the QWZ model with parameter $m\!=\!1$. Dots: $\partial\langle\hat N_w\rangle_R/\partial\lambda$ at $\lambda\!=\!0$, obtained by finite differences upon diagonalizing the non-Hermitian Hamiltonian. We considered a $36\times36$ open lattice for $\sigma\le4$, and $40\times40$ and $44\times44$ lattices on the torus for $\sigma\!=\!6$, $7$. Blue line:~$2\,{\rm Var}(\hat N_w)$, computed independently in the Hermitian ground state using a $256\times256$ torus. The agreement with the dots confirms the first equality in Eq.~\eqref{eq_window}. Dashed line:~the numerical value $\pi\,{\rm tr}\,\bar g\!\approx\!0.71$, obtained from the band structure, which is approached by the response in the large-$\sigma$ limit, in agreement with the second equality in Eq.~\eqref{eq_window}.}
\label{fig_static}
\end{figure}

Figure~\ref{fig_static} shows the global response, $\partial\langle\hat N_w\rangle_R/\partial\lambda$, as a function of the window width $\sigma$. The data obtained from the non-Hermitian Hamiltonian coincide with the variance $2\,{\rm Var}(\hat N_w)$, computed independently in the Hermitian ground state, which confirms the first equality in Eq.~\eqref{eq_window}. As $\sigma$ increases, both approach the value $\pi\,{\rm tr}\,\bar g$, obtained from the band structure, with corrections decreasing as $(\xi/\sigma)^2$, which confirms the second equality in Eq.~\eqref{eq_window}.

\begin{figure}[tb]
\centering
\includegraphics[width=\columnwidth]{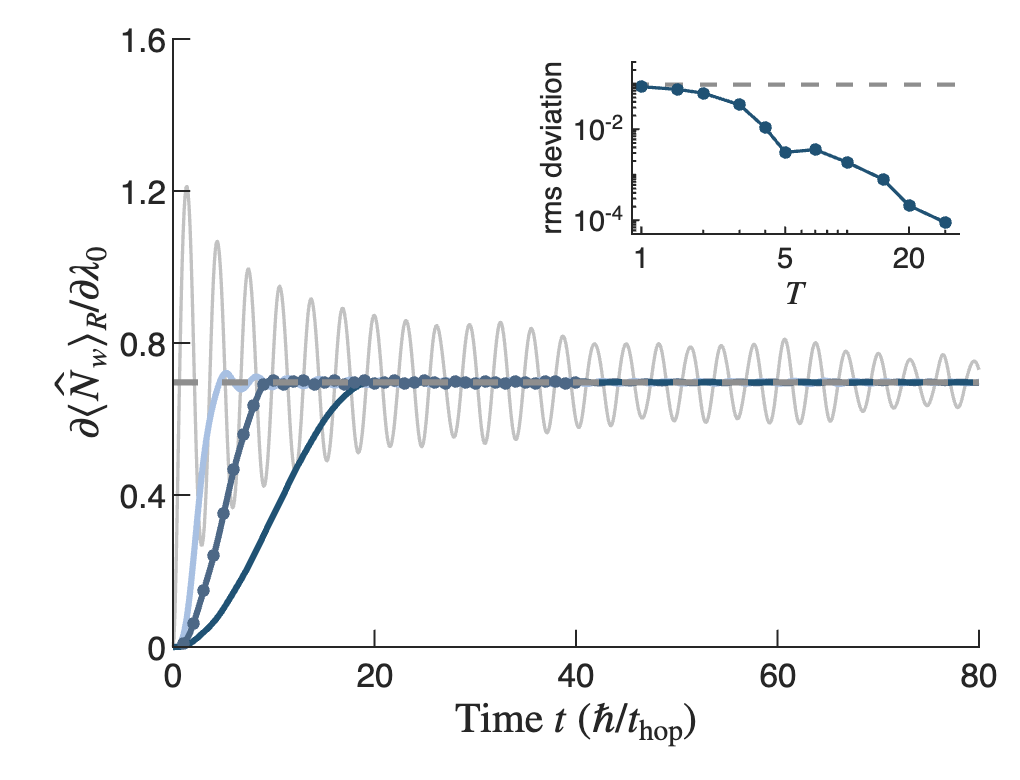}
\caption{Adiabatic preparation of the right ground state. Blue lines:~response during ramps $\lambda(t)\!=\!\lambda_0\sin^2(\pi t/2T)$ of duration $T\!=\!5$, $10$, $20$, from Eq.~\eqref{eq_ramp}. Dots:~result from exact non-Hermitian time evolution for a duration $T\!=\!10$. Dashed:~the value of the variance $2\,{\rm Var}(\hat N_w)$. Gray:~response after a sudden switch-on, $\dot\lambda (t)\!=\!\lambda_0\delta(t)$. Inset: root-mean-square deviation from $2\,{\rm Var}(\hat N_w)$ after the ramp, versus $T$; dashed line: sudden switch-on. Calculations were performed on a $24\times24$ lattice, using a Gaussian window of width $\sigma\!=\!3$. Hopping time defines our time units.}
\label{fig_ramp}
\end{figure}

\textit{Preparation and measurement.}---The right ground state must be prepared. We start from the Hermitian ground state $\vert\Psi_0\rangle$, switch on the gauge field with a profile $\lambda(t)$, with $\lambda(0)\!=\!0$, and evolve with $\hat H_{\lambda(t)}$. This evolution is linear but not unitary; expectation values are evaluated as in Eq.~\eqref{eq_right}. In loss-based implementations, the normalization corresponds to keeping the experimental runs in which no particle was lost (postselection)~\cite{Geier_2022,Ashida_2020}, whereas, in classical-wave platforms~\cite{Weidemann_2020,Helbig_2020}, it simply amounts to dividing by the total intensity. To first order in $\lambda$, the field produces the anti-Hermitian perturbation $i\lambda\hat J_w$, with $\hat J_w\!=\!i[\hat H,\hat N_w]$ the current that changes $\hat N_w$. Non-Hermitian linear response~\cite{Pan_2020,Geier_2022} then gives~\cite{SupMat}
\begin{multline}
\delta\langle\hat N_w(t)\rangle_R=2\lambda(t)\,{\rm Var}(\hat N_w)\\
-2\sum_{n\neq0}\vert\langle n\vert\hat N_w\vert0\rangle\vert^2\!\int_0^t\!{\rm d}t'\,\dot\lambda(t')\cos[\omega_n(t-t')] .\label{eq_ramp}
\end{multline}
The first term is the adiabatic response, Eq.~\eqref{eq_window}, at the instantaneous value $\lambda(t)$, while the second term describes the excitations created by the switch-on. Figure~\ref{fig_ramp} illustrates this preparation and resulting response. For a sudden switch-on, the response oscillates at the excitation energies, and reproduces $2\,{\rm Var}(\hat N_w)$ only on time average [Fig.~\ref{fig_ramp}, gray]. For a smooth ramp of duration $T$, the second term involves the Fourier transform of $\dot\lambda$ at the excitation energies, which is suppressed when $T\!\gg\!1/\Delta$, with $\Delta$ the gap. Accordingly, the response smoothly follows its adiabatic value during the ramp [Fig.~\ref{fig_ramp}, blue], and the deviation remaining after the ramp decreases rapidly with $T$ [Fig.~\ref{fig_ramp}, inset]. A direct non-Hermitian time evolution agrees with Eq.~\eqref{eq_ramp} [Fig.~\ref{fig_ramp}, dots], which validates this linear-response description. The chiral edge modes do not limit adiabaticity, since the window lies in the bulk. Moreover, the norm of the state is unchanged to first order in the field strength $\lambda$~\cite{Geier_2022}. 

In practice, nonreciprocal hoppings have been realized in ultracold atoms~\cite{Gong_2018,Liang_2022,JQI_2025}, photonic lattices~\cite{Weidemann_2020}, quantum walks~\cite{Xiao_2020}, and electrical circuits~\cite{Helbig_2020}. Alternatively, since $\langle\hat N_w\rangle_R$ is an exponentially tilted average over the Hermitian ground state, Eq.~\eqref{eq_tilt}, it can be obtained from site-resolved snapshots of $\vert\Psi_0\rangle$, weighted by $e^{2\lambda N_w}$, without losses or postselection~\cite{SupMat}.

\textit{The linear-response viewpoint.}---We now show that all the relations of Eqs.~\eqref{eq_key}--\eqref{eq_localpair} emerge from a single linear-response framework, which treats real and imaginary vector potentials on equal footing, and which does not rely on the similarity transformation of Eq.~\eqref{eq_sim}. Introducing $\hat K_{\bs v}\!=\!\sum_{\langle\bs r\bs r'\rangle}v_{\bs r'\bs r}\,\hat j_{\bs r\to\bs r'}$, where $v_{\bs r'\bs r}\!=\!\int_{\bs r}^{\bs r'}\bs v\cdot{\rm d}\bs l$ and $\hat j_{\bs r\to\bs r'}$ is the particle current on the bond from $\bs r$ to $\bs r'$, the Peierls substitution yields, to first order in the field,
\begin{equation}
\hat H_{\bs A}\simeq\hat H-\hat K_{\bs A} ,\qquad\hat H_{\bs\kappa}\simeq\hat H+i\hat K_{\bs\kappa} .\label{eq_coupling}
\end{equation}
The two couplings thus only differ by a factor $i$, and Eq.~\eqref{eq_coupling} holds for any $\bs\kappa$. We first illustrate this approach using a uniform field, and then comment on the applicability to generic slowly varying fields.

For a uniform field along $b$, the couplings reduce to $\hat K_{\bs A}\!=\!A^b\hat J^b$ and $\hat K_{\bs\kappa}\!=\!\kappa^b\hat J^b$, with $\hat J^b\!=\!i[\hat H,\hat X^b]$ the total current along $b$. The polarization along $a$, $P^a\!=\!\langle\hat X^a\rangle/N_c$, or $P^a_R\!=\!\langle\hat X^a\rangle_R/N_c$ for the imaginary field, is then given by Eq.~\eqref{eq_lehmann}, with $\hat O\!=\!\hat X^a$ and $\lambda\hat F\!=\!-A^b\hat J^b$ or $i\kappa^b\hat J^b$; we note that Eq.~\eqref{eq_lehmann} indeed also holds for non-Hermitian perturbations in the right ground state~\cite{SupMat}. Inserting $\langle n\vert\hat J^b\vert0\rangle\!=\!i\omega_n\langle n\vert\hat X^b\vert0\rangle$, with $\omega_n\!=\!E_n-E_0$, the factor $\omega_n$ cancels the energy denominator, and we obtain
\begin{equation}
\frac{\partial P^a}{\partial A^b}=-2\,{\rm Im}\,\bar Q_{ab} ,\qquad\frac{\partial P^a_R}{\partial\kappa^b}=2\,{\rm Re}\,\bar Q_{ab} ,\label{eq_ReIm}
\end{equation}
where
\begin{equation}
\bar Q_{ab}=\frac1{N_c}\sum_{n\neq0}\langle0\vert\hat X^a\vert n\rangle\langle n\vert\hat X^b\vert0\rangle=\bar g_{ab}-\frac i2\,\bar\Omega_{ab}\label{eq_QGT}
\end{equation}
is the quantum geometric tensor integrated over the Brillouin zone. The factor $i$ in the coupling of the imaginary field, Eq.~\eqref{eq_coupling}, thus turns the imaginary part of $\bar Q_{ab}$ into its real part, and Eq.~\eqref{eq_ReIm} gives $\partial P^a/\partial A^b\!=\!\bar\Omega_{ab}$ and $\partial P^a_R/\partial\kappa^b\!=\!2\bar g_{ab}$, i.e.~Eq.~\eqref{eq_key}~\cite{SupMat}. This analysis also clarifies how the imaginary field escapes the obstruction of Eq.~\eqref{eq_lehmann}:~a vector potential directly couples to the current, and its response is thus an unweighted sum over excited states.

The benefit of this formulation is that it does not rely on the similarity transformation. For generic gauge fields that vary slowly on the scale $\xi$, both the coupling and the response become local, so that the same tensor relates the local polarization to the local field, $\delta P^a_R(\bs r)\!=\!2\bar g_{ab}\kappa^b(\bs r)$, and charge conservation yields Eq.~\eqref{eq_localpair} for any slowly varying $\bs\kappa$~\cite{SupMat}. 

Equivalently, Eq.~\eqref{eq_ReIm} can be written in terms of current matrix elements, using $\langle0\vert\hat X^a\vert n\rangle\langle n\vert\hat X^b\vert0\rangle\!=\!\langle0\vert\hat J^a\vert n\rangle\langle n\vert\hat J^b\vert0\rangle/\omega_n^2$. Combined with the absorptive part of the Kubo formula, ${\rm Re}\,\sigma_{ab}(\omega)\!=\!\frac{\pi}{N_c\omega}\sum_{n\neq0}{\rm Re}[\langle0\vert\hat J^a\vert n\rangle\langle n\vert\hat J^b\vert0\rangle]\delta(\omega-\omega_n)$, the imaginary response then takes the form of a sum rule~\cite{Souza_2000}
\begin{equation}
\frac{\partial P^a_R}{\partial\kappa^b}=\frac{2}{\pi}\int_0^\infty{\rm d}\omega\,\frac{{\rm Re}\,\sigma_{ab}(\omega)}{\omega} ,\label{eq_optical}
\end{equation}
i.e.~the frequency-integrated optical absorption. The same steps give the dc Hall conductivity for the real gauge field, $\partial P^a/\partial A^b\!=\!-\sigma_{ab}$, which is also the origin of the St\v{r}eda formula. 

\textit{Absence of pumping.}---When the imaginary gauge field is ramped up slowly, the polarization is built up by a physical current, $j^a\!=\!2\bar g_{ab}\dot\kappa^b$, as it is built up by the Hall current, $j^a\!=\!\bar\Omega_{ab}\dot A^b$, for a real field~\cite{SupMat}. Despite the formal analogy with the polarization response to a real uniform vector potential, $\partial P^a/\partial A^b\!=\!\bar\Omega_{ab}$, the imaginary field does not pump charge, nor does it involve spectral flow~\cite{Halperin_1982,PeraltaGavensky_2025}. Pumping refers to a cycle, in which the field is varied slowly and brings the Hamiltonian back to itself, and the transported charge is the time integral of the adiabatic current. For a real field, the transported charge is set by $\bar\Omega_{ab}\Delta A^b$. Since a uniform vector potential is defined modulo a flux quantum, increasing $A^b$ by $2\pi/L_b$ produces a cycle with $\Delta A^b\neq0$, which transfers a quantized charge across the sample; in a finite sample, this transfer is accompanied by spectral flow involving chiral edge modes~\cite{Halperin_1982,PeraltaGavensky_2025}. In contrast, the imaginary field is not compact: different values of $\bs\kappa$ define different Hamiltonians, and a cycle necessarily consists of switching the field on and off again, i.e.~$\Delta\kappa^b\!=\!0$. The adiabatic current then carries particles one way during the switch-on and back during the switch-off, and the net transported charge, set by $2\bar g_{ab}\Delta\kappa^b$, vanishes.


\textit{Conclusions and perspectives.}---We have shown that imaginary gauge fields reveal the quantum metric through static responses of the right ground state. The relations in Eqs.~\eqref{eq_key}--\eqref{eq_localpair} thus provide a unifying picture that combines Laughlin-type and St\v{r}eda-type responses for the full quantum geometric tensor. 


Natural extensions include applications to correlated many-body systems, such as fractional Chern insulators~\cite{Onishi_2024}, as well as quantum magnets and spin liquids, where imaginary fields coupled to a conserved spin component could complement spectroscopic probes of quantum geometry~\cite{Yamazaki_2026,Bermond_2025}. Other directions include the generalization of energy-resolved St\v{r}eda-type responses~\cite{PeraltaGavensky_2025,Defossez_2026} in the context of imaginary fields, as well as momentum-resolved quantum-metric measurements using wavepackets or momentum-sensitive probes. Moreover, at higher orders in $\lambda$, Eq.~\eqref{eq_tilt} gives access to the higher cumulants of $\hat N_w$, which characterize the ground state beyond the quantum metric. Since the linear-response formalism equally applies to thermal states, finite-temperature extensions could also be explored, in connection with the geometry of thermal density matrices~\cite{Ji_2025}. In disordered insulators~\cite{Resta_1999,Souza_2000,Faugno_2026}, it would be interesting to relate the localization tensor probed here to the localization lengths extracted from imaginary gauge fields~\cite{Hatano_1996,Heussen_2021}.

More broadly, combining real and imaginary gauge fields could reveal the interplay between topology and quantum geometry. This is particularly appealing in three dimensions, e.g.~in axion insulators, where the magnetoelectric response, governed by $\bs E\cdot\bs B$~\cite{Qi_2008,Essin_2009}, could be probed with a real magnetic field and an imaginary electric field or vector potential. Floquet systems offer a natural platform for this outlook: in the extended (Sambe) space, a driven two-dimensional system becomes a three-dimensional lattice, whose axion angle manifests itself through the polarization along the photon axis~\cite{PeraltaGavensky_2026}; an imaginary field along this axis would then reveal the quantum metric associated with time and momentum, whose properties have been explored recently~\cite{He_2026,Dabiri_2026,Raj_2026}.

Topological responses to real gauge fields are also organized by the descent equations~\cite{Zumino_1984}, dimensional reduction~\cite{Qi_2008} and higher-form gauge fields~\cite{Palumbo_2018,Palumbo_2019}; whether the responses to imaginary gauge fields admit a similar hierarchy remains to be explored. Imaginary gravitomagnetic fields could similarly reveal the heat quantum metric~\cite{Bermond_2026}, in analogy with the thermal St\v{r}eda formula~\cite{Nomura_2012}, and connections with complex chemical potentials in field theory~\cite{Roberge_1986,Filothodoros_2016,Filothodoros_2023} deserve investigation. Altogether, non-Hermitian gauge fields offer a systematic route to the full quantum geometry of matter through static probes, complementary to the topological responses to real gauge fields.

\textit{Acknowledgments.}---We thank Ana\"is Defossez and Lucila Peralta Gavensky for discussions on similar themes. This work also benefited from interactions with Claude (Anthropic). This work was supported by the ERC (LATIS project), the Fondation ULB, and by the French government, managed by the Agence Nationale de la Recherche under the France 2030 programme, reference ANR-23-PETQ-0002.

\clearpage
\onecolumngrid

\begin{supplementalMaterials}

\begin{center}
{\large\bf {\blue Supplemental Material for:\\ Quantum geometry from non-Hermitian gauge fields: \\ A St\v{r}eda-type relation for the quantum metric}}\\[4pt]
Nathan Goldman and Baptiste Bermond
\end{center}
\vspace{8pt}


\section*{Outline}
\begin{itemize}
\item I. Responses to real gauge fields: From the Hall effect to the St\v{r}eda response (page~\pageref{SM_secI})
\item II. Non-Hermitian Hamiltonian, right and left eigenstates, and their expectation values (page~\pageref{SM_secII})
\item III. Static responses to general perturbations (page~\pageref{SM_secIII})
\item IV. Similarity transformation and response of the right ground state (page~\pageref{SM_secIV})
\item V. Covariance and the quantum metric (page~\pageref{SM_secV})
\item VI. Polarization and density responses to imaginary gauge fields (page~\pageref{SM_secVI})
\item VII. The Qi-Wu-Zhang model and its quantum geometry (page~\pageref{SM_secVII})
\item VIII. Preparation of the right ground state and adiabatic currents (page~\pageref{SM_secVIII})
\item IX. Unified linear-response framework for real and imaginary vector potentials (page~\pageref{SM_secIX})
\end{itemize}


\section*{I. Responses to real gauge fields: From the Hall effect to the St\v{r}eda response}
\phantomsection\label{SM_secI}

Here, we recall the standard responses of two-dimensional insulators to real gauge fields, which form the left column of Eqs.~\eqref{eq_key}--\eqref{eq_localpair}, and show how they follow from one another (Table~\ref{tab_real}). These relations rely on three basic identities: a change of polarization is carried by a current (up to divergence-free magnetization currents), charge conservation relates the density to the polarization, and the electric and magnetic fields derive from the potentials:
\begin{equation}
\bs j=\partial_t\bs P ,\qquad\delta n=-\bs\nabla\cdot\delta\bs P ,\qquad\bs E=-\bs\nabla\phi-\partial_t\bs A ,\qquad\bs B=\bs\nabla\times\bs A .\label{S_ident}
\end{equation}
It also relies on locality: in an insulator, the response to a field that varies slowly on the scale of the correlation length $\xi$ is set, at each point, by the local value of the field, with the coefficient of the uniform response.

\begin{table}[h!]
\caption{Responses of two-dimensional insulators to real gauge fields. The three responses are governed by the same geometric quantity, the integrated Berry curvature $\bar\Omega_{ab}$, with $\bar\Omega_{xy}\!=\!-C/2\pi$. They are related by $\bs j\!=\!\partial_t\bs P$ and $\delta n\!=\!-\bs\nabla\cdot\delta\bs P$, with $\bs E\!=\!-\partial_t\bs A$ and $\bs B\!=\!\bs\nabla\times\bs A$.}
\label{tab_real}
\begin{ruledtabular}
\renewcommand{\arraystretch}{1.6}
\begin{tabular}{lll}
response observable & relation & designation \\
\hline
current & $j^a\!=\!-\bar\Omega_{ab}E^b$ & Hall response \\
polarization & $\partial P^a/\partial A^b\!=\!\bar\Omega_{ab}$ & Laughlin's flux insertion (Thouless pump in 1D) \\
density & $\partial n/\partial B\!=\!C/2\pi$ & St\v{r}eda response \\
\end{tabular}
\end{ruledtabular}
\end{table}

\subsubsection*{Polarization response: Laughlin's flux insertion} In the modern theory of polarization~\cite{KingSmith_1993,Resta_1994}, the polarization of a filled band is a Berry phase,
\begin{equation}
\bs P=\int_{\BZ}\frac{{\rm d}^2k}{(2\pi)^2}\,\bs{\mathcal A}(\bs k) ,\qquad\bs{\mathcal A}(\bs k)=i\langle u_{\bs k}\vert\bs\nabla_{\bs k}u_{\bs k}\rangle ,
\end{equation}
where $\bs{\mathcal A}$ is the Berry connection. The polarization $\bs P$ is gauge dependent, but its changes are physical. A uniform vector potential, i.e.~a twist of the boundary conditions~\cite{Xiao_2010}, shifts the momenta, $\bs k\to\bs k-\bs A$, so that
\begin{equation}
P^a(\bs A)=\int_{\BZ}\frac{{\rm d}^2k}{(2\pi)^2}\,\mathcal A^a(\bs k-\bs A) ,\qquad\frac{\partial P^a}{\partial A^b}=-\int_{\BZ}\frac{{\rm d}^2k}{(2\pi)^2}\,\frac{\partial\mathcal A^a}{\partial k^b} .\label{eq_supmat_pump}
\end{equation}
Choosing a gauge that is smooth and periodic along $k^a$, the integral of the total derivative $\partial\mathcal A^b/\partial k^a$ vanishes. Adding this vanishing term in Eq.~\eqref{eq_supmat_pump} then yields an evidently gauge-invariant polarization response,
\begin{equation}
\frac{\partial P^a}{\partial A^b}=\int_{\BZ}\frac{{\rm d}^2k}{(2\pi)^2}\bigg(\frac{\partial\mathcal A^b}{\partial k^a}-\frac{\partial\mathcal A^a}{\partial k^b}\bigg)=\bar\Omega_{ab} , \label{eq_laughlin}
\end{equation}
which is dictated by the many-body (integrated) Berry curvature. It is related to the Chern number of the filled band through $C\!=\!- 2 \pi \bar\Omega_{xy}$. Equation~\eqref{eq_laughlin} is Laughlin's flux-insertion argument~\cite{Laughlin_1981}: threading a flux quantum, $\Delta A^b\!=\!2\pi/L_b$, transfers $C$ particles across the sample; its one-dimensional analog, with $k_y$ replaced by an external parameter, is the Thouless pump~\cite{Thouless_1983,Xiao_2010}.

\subsubsection*{From Laughlin's pump to the Hall response} For a uniform potential $\bs A(t)$ varying slowly in time, with $\bs E\!=\!-\partial_t\bs A$, Eqs.~\eqref{S_ident} and \eqref{eq_laughlin} give
\begin{equation}
j^a=\partial_tP^a=\frac{\partial P^a}{\partial A^b}\,\partial_tA^b=-\bar\Omega_{ab}E^b ,\label{S_hall}
\end{equation}
the Hall response. With $\bs j\!=\!\sigma_H\,\bs E\times\hat{\bs z}$, i.e.~$j^x\!=\!\sigma_HE^y$, and $\sigma_H\!=\!C/2\pi$, this fixes the convention $\bar\Omega_{xy}\!=\!-\bar\Omega_{yx}\!=\!-C/2\pi$ used in the main text.

\subsubsection*{From Laughlin's pump to the St\v{r}eda response} For a static vector potential $\bs A(\bs r)$ varying slowly on the scale $\xi$, the polarization responds locally, with the coefficient of the uniform response (see Sec.~IX for a microscopic derivation),
\begin{equation}
\delta P^a(\bs r)=\bar\Omega_{ab}A^b(\bs r) .
\end{equation}
Charge conservation, Eq.~\eqref{S_ident}, then gives
\begin{equation}
\delta n=-\partial_a\delta P^a=-\bar\Omega_{ab}\,\partial_aA^b=-\bar\Omega_{xy}\big(\partial_xA^y-\partial_yA^x\big)=\frac{C}{2\pi}\,B ,\label{S_streda_loc}
\end{equation}
the local St\v{r}eda formula, Eq.~\eqref{eq_streda}. Only the antisymmetric part of $\partial_aA^b$, the magnetic field, contributes, because $\bar\Omega_{ab}$ is antisymmetric.

\subsubsection*{From the Hall effect to the St\v{r}eda response} Equivalently, when the magnetic field through a bulk region increases slowly, the Maxwell-Faraday equation produces an electric field, which drives the Hall current:
\begin{equation}
\bs\nabla\times\bs E=-\partial_tB\,\hat{\bs z} ,\qquad\bs j=\sigma_H\,\bs E\times\hat{\bs z} ,\qquad\bs\nabla\cdot\bs j=\sigma_H\,\hat{\bs z}\cdot(\bs\nabla\times\bs E)=-\sigma_H\,\partial_tB .
\end{equation}
The continuity equation, 
\begin{equation}
\partial_tn\!=\!-\bs\nabla\cdot\bs j\!=\!\sigma_H\,\partial_tB,
\end{equation}
then gives 
\begin{equation}
\partial n/\partial B\!=\!\sigma_H\!=\!C/2\pi.
\end{equation}
This static (equilibrium) response thus gives access to a transport coefficient, the Hall conductivity.

The three relations summarized in Table~\ref{tab_real} are thus three facets of the same Hall response, encoded in the Chern-Simons action $S_{\rm CS}\!=\!\frac{C}{4\pi}\int{\rm d}^3x\,\epsilon^{\mu\nu\rho}A_\mu\partial_\nu A_\rho$~\cite{Qi_2008}. They are governed by the antisymmetric part of the quantum geometric tensor; the responses to imaginary vector potentials derived below provide their counterparts for the symmetric part.

\section*{II. Non-Hermitian Hamiltonian, right and left eigenstates, and their expectation values}
\phantomsection\label{SM_secII}

\subsubsection*{Lattice Hamiltonian} We consider fermions on a lattice, with unit cells labelled by their position $\bs r$ (orbital indices are omitted when they play no role), and the Hermitian Hamiltonian
\begin{equation}
\hat H=\sum_{\bs r,\bs r'}t_{\bs r'\bs r}\,\hat c^\dagger_{\bs r'}\hat c_{\bs r}+\hat H_{\rm int} ,\qquad t_{\bs r\bs r'}=t^*_{\bs r'\bs r} ,\label{S_H}
\end{equation}
where $t_{\bs r'\bs r}$ is the amplitude for hopping from $\bs r$ to $\bs r'$, including on-site terms and any possible Peierls phase factors, and $\hat H_{\rm int}$ contains density-density interactions. Its eigenstates are $\hat H\vert n\rangle\!=\!E_n\vert n\rangle$, with $\vert0\rangle\!\equiv\!\vert\Psi_0\rangle$ the ground state, which is assumed to be gapped.

\subsubsection*{Complex vector potential} The complex vector potential $\cA\!=\!\bs A-i\bs\kappa$ enters through the Peierls factor $t_{\bs r'\bs r}\to t_{\bs r'\bs r}\,e^{i\int_{\bs r}^{\bs r'}\cA\cdot{\rm d}\bs l}$. For a real potential, this factor is a phase, $t_{\bs r\bs r'}\!=\!t^*_{\bs r'\bs r}$ is preserved, and the Hamiltonian stays Hermitian. For a purely imaginary potential, $\cA\!=\!-i\bs\kappa$, with $\kappa_{\bs r'\bs r}\!=\!\int_{\bs r}^{\bs r'}\bs\kappa\cdot{\rm d}\bs l$,
\begin{equation}
t_{\bs r'\bs r}\to t_{\bs r'\bs r}\,e^{\kappa_{\bs r'\bs r}} ,\qquad t_{\bs r\bs r'}\to t_{\bs r\bs r'}\,e^{-\kappa_{\bs r'\bs r}}.
\end{equation}
Hopping along $\bs\kappa$ is thus enhanced and hopping against it is suppressed. The hoppings are nonreciprocal, and the Hamiltonian $\hat H_{\bs\kappa}$ is non-Hermitian. For a curl-free field, 
\begin{equation}
\bs\kappa\!=\!\lambda\bs\nabla w,
\end{equation}
the line integral is path independent, $\kappa_{\bs r'\bs r}\!=\!\lambda[w(\bs r')-w(\bs r)]$, which gives Eq.~\eqref{eq_hop}. The corresponding Hamiltonian is denoted $\hat H_\lambda$.

\subsubsection*{Right and left eigenvectors} A non-Hermitian Hamiltonian has distinct right and left eigenvectors,
\begin{align}
\hat H_\lambda\vert R_n\rangle=E_n\vert R_n\rangle ,\qquad\langle L_n\vert\hat H_\lambda=E_n\langle L_n\vert .
\end{align}
For a diagonalizable $\hat H_\lambda$ and a suitable normalization, one has biorthogonality and completeness,
\begin{align}
\langle L_m\vert R_n\rangle=\delta_{mn} ,\qquad\sum_n \vert R_n\rangle\langle L_n\vert = 1.
\end{align}
The eigenvalues $E_n$ are in general complex; for the curl-free field considered in this work, they are real and independent of $\lambda$ (Sec.~IV). The time evolution generated by $\hat H_\lambda$ propagates the right eigenvectors,
\begin{equation}
e^{-i\hat H_\lambda t}\vert\psi\rangle=\sum_ne^{-iE_nt}\vert R_n\rangle\langle L_n\vert\psi\rangle ,\qquad e^{-i\hat H_\lambda t}\vert R_n\rangle=e^{-iE_nt}\vert R_n\rangle ,
\end{equation}
so that the states prepared by the non-Hermitian evolution are right eigenvectors, or superpositions of them. For free fermions, the many-body right eigenstates are Slater determinants of single-particle right eigenvectors; the right ground state $\vert\Psi_R\rangle$ is the Slater determinant of the single-particle right eigenvectors of the filled band.

\subsubsection*{Expectation values} Two expectation values are commonly used for non-Hermitian systems. The right-state average [Eq.~\eqref{eq_right}],
\begin{equation}
\langle\hat O\rangle_R=\frac{\langle\Psi_R\vert\hat O\vert\Psi_R\rangle}{\langle\Psi_R\vert\Psi_R\rangle} ,\label{eq_S13}
\end{equation}
is the ordinary expectation value in the state $\vert\Psi_R\rangle$, i.e.~the value measured on the state prepared by the non-Hermitian evolution. The non-Hermitian evolution is linear but not unitary, and it changes the norm of the state: the normalization in Eq.~\eqref{eq_right} should be performed in addition to the Schr\"odinger evolution. 


The biorthogonal average, $\langle L_0\vert\hat O\vert R_0\rangle$, is instead natural for spectral properties. For the curl-free field, the explicit eigenvectors of Sec.~IV, $\vert R_n\rangle\!=\!e^{\lambda\hat N_w}\vert n\rangle$ and $\langle L_n\vert\!=\!\langle n\vert e^{-\lambda\hat N_w}$, give
\begin{equation}
\langle L_0\vert\hat O\vert R_0\rangle=\langle\Psi_0\vert e^{-\lambda\hat N_w}\hat O\,e^{\lambda\hat N_w}\vert\Psi_0\rangle=\langle\Psi_0\vert\hat O\vert\Psi_0\rangle ,
\end{equation}
for any $\hat O$ commuting with $\hat N_w$, such as the density or the polarization, independently of $\lambda$. The curl-free imaginary field therefore leaves both the spectrum and the biorthogonal averages unchanged: its effect is only revealed by the right ground state.

\section*{III. Static responses to general perturbations}
\phantomsection\label{SM_secIII}

\subsubsection*{Perturbed right ground state} Let $\hat H+\hat V$, with $\hat V$ weak, Hermitian or not. Rayleigh-Schr\"odinger perturbation theory does not require Hermiticity: inserting $\vert R_0\rangle\!=\!\vert0\rangle+\vert\delta R\rangle$, with $\langle0\vert\delta R\rangle\!=\!0$, in $(\hat H+\hat V)\vert R_0\rangle\!=\!(E_0+\delta E)\vert R_0\rangle$, and projecting onto $\langle n\vert$, $n\!\neq\!0$, gives, to first order,
\begin{equation}
\vert\delta R\rangle=\sum_{n\neq0}\vert n\rangle\,\frac{\langle n\vert\hat V\vert0\rangle}{E_0-E_n} ,\qquad\delta E=\langle0\vert\hat V\vert0\rangle .
\end{equation}
For a Hermitian $\hat V$, $\vert R_0\rangle$ is the perturbed ground state; for a non-Hermitian $\hat V$, it is the perturbed right ground state.

\subsubsection*{Right-state average} For a Hermitian observable $\hat O$, and to first order in the perturbation, Eq.~\eqref{eq_S13} then yields
\begin{equation}
\langle\hat O\rangle_R=\frac{\langle0\vert\hat O\vert0\rangle+2\,{\rm Re}\langle0\vert\hat O\vert\delta R\rangle}{1+2\,{\rm Re}\langle0\vert\delta R\rangle}=\langle\hat O\rangle+2\,{\rm Re}\sum_{n\neq0}\frac{\langle0\vert\hat O\vert n\rangle\langle n\vert\hat V\vert0\rangle}{E_0-E_n} .\label{eq_pertR}
\end{equation}
This expression holds for both Hermitian and non-Hermitian perturbations. For a Hermitian perturbation, $\hat V\!=\!\lambda\hat F$, it gives Eq.~\eqref{eq_lehmann},
\begin{equation}
\frac{\partial\langle\hat O\rangle}{\partial\lambda}=-2\,{\rm Re}\sum_{n\neq0}\frac{\langle0\vert\hat O\vert n\rangle\langle n\vert\hat F\vert0\rangle}{\omega_n} , \qquad \omega_n\!=\!E_n-E_0 . \label{eq_pertR_bis}
\end{equation}

We point out that each excited-state contribution to Eq.~\eqref{eq_pertR_bis} is weighted by the factor $1/\omega_n$. For $\hat O\!=\!\hat F\!=\!\hat X^a$, this gives the polarizability. 
By contrast, the many-body (or integrated) quantum metric corresponds to the unweighted sum (Secs.~V and IX)
\begin{equation}
\bar g_{ab}=\frac1{N_c}{\rm Re}\sum_{n\neq0}\langle0\vert\hat X^a\vert n\rangle\langle n\vert\hat X^b\vert0\rangle .
\end{equation}
The imaginary vector potential introduced in the main text probes this quantum-geometric quantity in two equivalent ways:~through a similarity transformation (Sec.~IV), which provides the response without any energy denominator, and through its coupling to the current, whose matrix elements supply a factor $\omega_n$ that cancels the energy denominator of Eq.~\eqref{eq_pertR_bis} (Sec.~IX).

\section*{IV. Similarity transformation and response of the right ground state}
\phantomsection\label{SM_secIV}

\subsubsection*{Similarity transformation} Let $\hat N_w\!=\!\sum_{\bs r}w(\bs r)\hat n_{\bs r}$ and $\hat S\!=\!e^{\lambda\hat N_w}$, with $\lambda$ real. Since $[\hat N_w,\hat c^\dagger_{\bs r}]\!=\!w(\bs r)\hat c^\dagger_{\bs r}$ and $[\hat N_w,\hat c_{\bs r}]\!=\!-w(\bs r)\hat c_{\bs r}$, the series $e^XYe^{-X}\!=\!Y+[X,Y]+\frac1{2!}[X,[X,Y]]+\dots$ gives
\begin{equation}
\hat S\hat c^\dagger_{\bs r}\hat S^{-1}=e^{\lambda w(\bs r)}\hat c^\dagger_{\bs r} ,\qquad\hat S\hat c_{\bs r}\hat S^{-1}=e^{-\lambda w(\bs r)}\hat c_{\bs r} .
\end{equation}
Hence $\hat S\hat c^\dagger_{\bs r'}\hat c_{\bs r}\hat S^{-1}\!=\!e^{\lambda[w(\bs r')-w(\bs r)]}\hat c^\dagger_{\bs r'}\hat c_{\bs r}$, which is the factor of Eq.~\eqref{eq_hop}, while $\hat S\hat n_{\bs r}\hat S^{-1}\!=\!\hat n_{\bs r}$ leaves on-site terms and density-density interactions unchanged. Therefore, we obtain that the perturbed and unperturbed Hamiltonians are simply related by a similarity transformation
\begin{equation}
\hat H_\lambda=e^{\lambda\hat N_w}\,\hat H\,e^{-\lambda\hat N_w} ,\label{supmat_eq_sim}
\end{equation}
which is Eq.~\eqref{eq_sim} in the main text. We stress that this result is exact in the perturbation $\lambda$, and that it is thus valid for correlated systems. 

\subsubsection*{Right and left eigenstates} From Eq.~\eqref{supmat_eq_sim}, one has $\hat H_\lambda(e^{\lambda\hat N_w}\vert n\rangle)\!=\!E_n(e^{\lambda\hat N_w}\vert n\rangle)$, so that
\begin{equation}
\vert R_n\rangle=e^{\lambda\hat N_w}\vert n\rangle ,\qquad\langle L_n\vert=\langle n\vert e^{-\lambda\hat N_w} ,\qquad\langle L_m\vert R_n\rangle=\delta_{mn} ,\qquad\langle R_m\vert R_n\rangle=\langle m\vert e^{2\lambda\hat N_w}\vert n\rangle .
\end{equation}
The spectrum is real and independent of $\lambda$, and the non-unitary evolution can be decomposed as
\begin{equation}
e^{-i\hat H_\lambda t}\!=\!e^{\lambda\hat N_w}e^{-i\hat Ht}e^{-\lambda\hat N_w}.
\end{equation}

\subsubsection*{The case of free fermions} For $\hat H\!=\!\sum h_{\bs r'\bs r}\hat c^\dagger_{\bs r'}\hat c_{\bs r}$, the single-particle matrix becomes $h_\lambda\!=\!e^{\lambda W}he^{-\lambda W}$, with $W\!=\!{\rm diag}\,w(\bs r)$, whose right eigenvectors are $\phi^R_j\!=\!e^{\lambda W}\phi_j$, with unchanged energies. For an orbital $\phi$, with $\hat c^\dagger_\phi\!=\!\sum_{\bs r}\phi(\bs r)\hat c^\dagger_{\bs r}$, $e^{\lambda\hat N_w}\hat c^\dagger_\phi e^{-\lambda\hat N_w}\!=\!\hat c^\dagger_{\phi^R}$. Inserting $1\!=\!e^{-\lambda\hat N_w}e^{\lambda\hat N_w}$ between the creation operators of $\vert\Psi_0\rangle\!=\!\hat c^\dagger_{\phi_1}\cdots\hat c^\dagger_{\phi_N}\vert{\rm vac}\rangle$, and using $e^{\lambda\hat N_w}\vert{\rm vac}\rangle\!=\!\vert{\rm vac}\rangle$,
\begin{equation}
e^{\lambda\hat N_w}\vert\Psi_0\rangle=\hat c^\dagger_{\phi^R_1}\cdots\hat c^\dagger_{\phi^R_N}\vert{\rm vac}\rangle=\vert\Psi_R\rangle ,
\end{equation}
the Slater determinant of the filled right eigenvectors. 

For a real pure gauge, $\bs A\!=\!\lambda\bs\nabla w$, the same steps involve the unitary operator $e^{i\lambda\hat N_w}$, which leaves every density unchanged:~the quantum-geometric response discussed in this work originates from the non-unitarity of $e^{\lambda\hat N_w}$.

\subsubsection*{Reconstructing the non-Hermitian response through Hermitian evolution} For any observable $\hat O$ that commutes with $\hat N_w$, Eq.~\eqref{eq_right} gives
\begin{equation}
\langle\hat O\rangle_R=\frac{\langle\Psi_0\vert\hat O\,e^{2\lambda\hat N_w}\vert\Psi_0\rangle}{\langle\Psi_0\vert e^{2\lambda\hat N_w}\vert\Psi_0\rangle}, \label{eq_right_response_supmat}
\end{equation}
which is Eq.~\eqref{eq_tilt} in the main text. 

In the occupation-number basis, i.e.~the many-body Fock states $\{\vert c\rangle\}$ with definite occupations of all lattice sites (``snapshot" configurations), the observables $\hat O$ and $\hat N_w$ are diagonal, with eigenvalues $O(c)$ and $N_w(c)\!=\!\sum_{\bs r}w(\bs r)n_{\bs r}(c)$. We then have the following expression for the right-state average
\begin{equation}
\langle\hat O\rangle_R=\frac{\sum_cp_c\,O(c)\,e^{2\lambda N_w(c)}}{\sum_cp_c\,e^{2\lambda N_w(c)}} ,
\end{equation}
with $p_c\!=\!\vert\langle c\vert\Psi_0\rangle\vert^2$ the probability of observing the configuration $c$ in a site-resolved measurement of $\vert\Psi_0\rangle$. Hence, the right-state average is an ``exponentially tilted" average over the snapshot distribution of the Hermitian ground state. In practice, it can be obtained by weighting site-resolved snapshots of $\vert\Psi_0\rangle$ with $e^{2\lambda N_w(c)}$, without performing any non-Hermitian evolution.

\subsubsection*{First order response} Expanding $e^{2\lambda\hat N_w}\!=\!1+2\lambda\hat N_w+O(\lambda^2)$ in the numerator and denominator of Eq.~\eqref{eq_right_response_supmat}, one obtains
\begin{equation}
\langle\hat O\rangle_R=\frac{\langle\hat O\rangle+2\lambda\langle\hat O\hat N_w\rangle}{1+2\lambda\langle\hat N_w\rangle}+O(\lambda^2)=\langle\hat O\rangle+2\lambda\big(\langle\hat O\hat N_w\rangle-\langle\hat O\rangle\langle\hat N_w\rangle\big)+O(\lambda^2) ,
\end{equation}
so that the non-Hermitian response reads
\begin{equation}
\frac{\partial\langle\hat O\rangle_R}{\partial\lambda}\bigg\vert_0=2\,{\rm Cov}(\hat O,\hat N_w) ,
\end{equation}
which is Eq.~\eqref{eq_cov} in the main text. This first-order response is general, and is thus valid for correlated systems.

\section*{V. Covariance and the quantum metric}
\phantomsection\label{SM_secV}

\subsubsection*{Properties of the density correlations} Defining $\delta\hat n_{\bs r}\!=\!\hat n_{\bs r}-\langle\hat n_{\bs r}\rangle$, the connected correlations $\langle\delta\hat n_{\bs r}\delta\hat n_{\bs r'}\rangle$ depend only on $\bs d\!=\!\bs r'-\bs r$ in the bulk. They satisfy two properties. (P1) Parity: since $\hat n_{\bs 0}$ and $\hat n_{\bs d}$ commute, translation invariance gives $\langle\delta\hat n_{\bs 0}\delta\hat n_{\bs d}\rangle\!=\!\langle\delta\hat n_{\bs 0}\delta\hat n_{-\bs d}\rangle$, without any inversion symmetry of the lattice system. (P2) Sum rule: the ground state has a definite particle number, $\delta\hat N\vert\Psi_0\rangle\!=\!0$, so that $\sum_{\bs r'}\langle\delta\hat n_{\bs r}\delta\hat n_{\bs r'}\rangle\!=\!\langle\delta\hat n_{\bs r}\delta\hat N\rangle\!=\!0$.

\subsubsection*{Covariance in terms of differences of the weights} Defining $\delta\hat N_w\!=\!\sum_{\bs r}w(\bs r)\delta\hat n_{\bs r}$, the corresponding covariance reads ${\rm Cov}(\hat N_w,\hat N_{w'})\!=\!\sum_{\bs r,\bs r'}w(\bs r)w'(\bs r')\langle\delta\hat n_{\bs r}\delta\hat n_{\bs r'}\rangle$. Symmetrizing in $\bs r\leftrightarrow\bs r'$ and using the decomposition
\begin{equation}
\tfrac12\big[w(\bs r)w'(\bs r')+w(\bs r')w'(\bs r)\big]=\tfrac12\big[w(\bs r)w'(\bs r)+w(\bs r')w'(\bs r')\big]-\tfrac12\big[w(\bs r)-w(\bs r')\big]\big[w'(\bs r)-w'(\bs r')\big] ,
\end{equation}
the contribution of the first bracket drops out by (P2), and
\begin{equation}
{\rm Cov}(\hat N_w,\hat N_{w'})=-\frac12\sum_{\bs r,\bs r'}\big[w(\bs r)-w(\bs r')\big]\big[w'(\bs r)-w'(\bs r')\big]\,\langle\delta\hat n_{\bs r}\delta\hat n_{\bs r'}\rangle, \label{eq_vardiff_supmat}
\end{equation}
which is Eq.~\eqref{eq_vardiff} in the main text. Hence, the covariance is only sensitive to the variations of the weights.

\subsubsection*{Gradient expansion} The correlations decay beyond the correlation length $\xi$, so that only $\vert\bs r-\bs r'\vert\!\lesssim\!\xi$ contributes to Eq.~\eqref{eq_vardiff_supmat}. If the weights vary on a scale $\sigma\!\gg\!\xi$, we write $\bs r'\!=\!\bs r+\bs d$ and expand $w(\bs r+\bs d)-w(\bs r)\!=\!d^a\partial_aw+\frac12d^ad^b\partial_a\partial_bw+\dots$; each additional order in this series thus brings a factor of order $\xi/\sigma$. To leading order, with $\sum_{\bs r}\to\int{\rm d}^2r$,
\begin{equation}
{\rm Cov}(\hat N_w,\hat N_{w'})\simeq M_{ab}\int{\rm d}^2r\,\partial_aw\,\partial_bw' ,\qquad M_{ab}=-\frac12\sum_{\bs d}d^ad^b\,\langle\delta\hat n_{\bs 0}\delta\hat n_{\bs d}\rangle ,\label{S_M}
\end{equation}
which is Eq.~\eqref{eq_moment} in the main text. 

For $w'\!=\!w$, the third-order term is odd in $\bs d$ and vanishes according to the property (P1); the fourth-order terms combine, after an integration by parts, into
\begin{equation}
{\rm Var}(\hat N_w)=M_{ab}\int{\rm d}^2r\,\partial_aw\,\partial_bw+\frac1{24}\sum_{\bs d}\langle\delta\hat n_{\bs 0}\delta\hat n_{\bs d}\rangle\int{\rm d}^2r\,\big[(\bs d\cdot\bs\nabla)^2w\big]^2+\dots ,
\end{equation}
where the correction is of order $(\xi/\sigma)^2$.

\subsubsection*{Second moment of the density correlations and the quantum metric} We now show that $M_{ab}\!=\!\bar g_{ab}$ for a filled band. Defining the Fourier transform $\hat c_{\bs r\alpha}\!=\!N_c^{-1/2}\sum_{\bs k}e^{-i\bs k\cdot\bs r}\hat c_{\bs k\alpha}$, where $\alpha$ is the orbital index, the correlation matrix of a filled band with Bloch projector $\mathcal P(\bs k)$ is
\begin{equation}
G_{\bs r\alpha,\bs r'\beta}\equiv\langle\hat c^\dagger_{\bs r\alpha}\hat c_{\bs r'\beta}\rangle=\frac1{N_c}\sum_{\bs k}e^{i\bs k\cdot(\bs r-\bs r')}\mathcal P_{\beta\alpha}(\bs k). \label{G_matrix_supmat}
\end{equation}
Using Wick's theorem and considering a Slater determinant, the correlator entering $M_{ab}$ in Eq.~\eqref{S_M} reads  $\langle\delta\hat n_{\bs r}\delta\hat n_{\bs r'}\rangle\!=\!-\sum_{\alpha\beta}\vert G_{\bs r\alpha,\bs r'\beta}\vert^2$, for $\bs r\!\ne\!\bs r'$. Hence, one obtains the useful expression 
\begin{equation}
M_{ab}\!=\!\frac12\sum_{\bs d}d^ad^bF(\bs d), \qquad F(\bs d)\!=\!\sum_{\alpha\beta}\vert G_{\bs 0\alpha,\bs d\beta}\vert^2.
\end{equation}
Inserting the correlation matrix $G_{\bs 0\alpha,\bs d\beta}$ of Eq.~\eqref{G_matrix_supmat} into $F(\bs d)$, and using $\mathcal P^*_{\beta\alpha}\!=\!\mathcal P_{\alpha\beta}$, one obtains
\begin{equation}
F(\bs d)=\frac1{N_c^2}\sum_{\bs k,\bs k'}e^{-i(\bs k-\bs k')\cdot\bs d}\sum_{\alpha\beta}\mathcal P_{\beta\alpha}(\bs k)\mathcal P_{\alpha\beta}(\bs k')=\frac1{N_c^2}\sum_{\bs k,\bs k'}e^{-i(\bs k-\bs k')\cdot\bs d}\,{\rm tr}\big[\mathcal P(\bs k)\mathcal P(\bs k')\big] .
\end{equation}
The Fourier transform of the quantity $F(\bs d)$ then yields
\begin{equation}
\tilde F(\bs q)=\sum_{\bs d}F(\bs d)\,e^{-i\bs q\cdot\bs d}=\frac1{N_c}\sum_{\bs k}{\rm tr}\big[\mathcal P(\bs k)\mathcal P(\bs k+\bs q)\big]=\int_{\BZ}\frac{{\rm d}^2k}{(2\pi)^2}\,{\rm tr}\big[\mathcal P(\bs k)\mathcal P(\bs k+\bs q)\big] .
\end{equation}
The second moment associated with the quantity $F(\bs d)$ can then be written in terms of the projectors as
\begin{equation}
\sum_{\bs d}d^ad^bF(\bs d)=-\partial_{q^a}\partial_{q^b}\tilde F\big\vert_{\bs q=\bs0}=-\int_{\BZ}\frac{{\rm d}^2k}{(2\pi)^2}\,{\rm tr}\big(\mathcal P\,\partial_a\partial_b\mathcal P\big) .
\end{equation}
Using the property $\mathcal P^2\!=\!\mathcal P$, one has $\partial_b\mathcal P\!=\!\mathcal P\,\partial_b\mathcal P+\partial_b\mathcal P\,\mathcal P$, such that ${\rm tr}(\mathcal P\,\partial_a\partial_b\mathcal P)\!=\!-{\rm tr}(\partial_a\mathcal P\,\partial_b\mathcal P)$. Altogether, one obtains the desired result
\begin{equation}
M_{ab}=\frac12\int_{\BZ}\frac{{\rm d}^2k}{(2\pi)^2}\,{\rm tr}(\partial_a\mathcal P\,\partial_b\mathcal P)=\bar g_{ab} .\label{eq_Sg}
\end{equation}
This establishes the relation between the second moment of the density correlations and the many-body (integrated) quantum metric.


\subsubsection*{Relation to the static structure factor} The second moment of the density correlations corresponds to the small-$\bs q$ behavior of the static structure factor per unit cell, 
\begin{equation}
S(\bs q)\!=\!\frac1{N_c}\langle\delta\hat\rho_{\bs q}\delta\hat\rho_{-\bs q}\rangle\!=\!\sum_{\bs d}\langle\delta\hat n_{\bs 0}\delta\hat n_{\bs d}\rangle e^{-i\bs q\cdot\bs d},
\end{equation}
where $\hat\rho_{\bs q}\!=\!\sum_{\bs r}e^{-i\bs q\cdot\bs r}\hat n_{\bs r}$. According to the property (P2), $S(\bs 0)\!=\!0$, and by (P1) the linear term vanishes, so that
\begin{equation}
S(\bs q)=M_{ab}\,q^aq^b+O(q^4)=\bar g_{ab}\,q^aq^b+O(q^4) .\label{eq_SF}
\end{equation}
This relation between the static structure factor and quantum geometry was explored in Ref.~\cite{Onishi_2025}.

\subsubsection*{The non-Hermitian response and the probing of the full quantum metric} Considering the observable $\hat O\!=\!\hat N_w$, Eqs.~\eqref{eq_cov}, \eqref{S_M} and \eqref{eq_Sg} lead to a key relation between the non-Hermitian response and the quantum metric,
\begin{equation}
\frac{\partial\langle\hat N_w\rangle_R}{\partial\lambda}\bigg\vert_0=2\,{\rm Var}(\hat N_w)\simeq2\,\bar g_{ab}\int{\rm d}^2r\,\partial_aw\,\partial_bw ,
\end{equation}
which was presented in Eq.~\eqref{eq_window} in the main text. For a Gaussian window, $w\!=\!e^{-r^2/2\sigma^2}$, one obtains
\begin{equation}
\int{\rm d}^2r\,\partial_aw\,\partial_bw=\frac1{\sigma^4}\int{\rm d}^2r\,x^ax^b\,e^{-r^2/\sigma^2}=\frac\pi2\,\delta_{ab} ,
\end{equation}
so that 
\begin{equation}
2\,{\rm Var}(\hat N_w)\!\simeq\!\pi\,{\rm tr}\,\bar g.
\end{equation}
Hence, the non-Hermitian response of this local probe is independent of $\sigma$, and it directly reflects the quantum geometry in the bulk, up to $(\xi/\sigma)^2$ corrections. 

The full quantum metric can then be accessed by using anisotropic windows, $w\!=\!e^{-\bs r\cdot\Gamma\bs r/2}$, with $\Gamma$ a positive symmetric matrix. In this case, $\int{\rm d}^2r\,\partial_aw\,\partial_bw\!=\!\pi\Gamma_{ab}/(2\sqrt{\det\Gamma})$, such that the variance now relates to all the components of the quantum metric,
\begin{equation}
2\,{\rm Var}(\hat N_w)\simeq\frac{\pi\,(\bar g_{xx}\Gamma_{xx}+\bar g_{yy}\Gamma_{yy}+2\bar g_{xy}\Gamma_{xy})}{\sqrt{\det\Gamma}}.\label{eq_aniso}
\end{equation}
In practice, varying $\Gamma_{xx}$, $\Gamma_{yy}$ and $\Gamma_{xy}$ gives access to all the components of the metric $\bar g_{ab}$.

\section*{VI. Polarization and density responses to imaginary gauge fields}
\phantomsection\label{SM_secVI}

\subsubsection*{Polarization response} For a uniform field along $b$, $w\!=\!x^b$, $\hat N_w\!=\!\hat X^b$ and $\kappa^b\!=\!\lambda$. Inserting $\hat O\!=\!\hat X^a$ in Eq.~\eqref{eq_cov}, which indeed commutes with $\hat X^b$, and dividing by $N_c$, one obtains
\begin{equation}
\frac{\partial P^a_R}{\partial\kappa^b}=\frac{2\,{\rm Cov}(\hat X^a,\hat X^b)}{N_c} .\label{sp_eq_polar}
\end{equation}
The corresponding covariance explicitly reads [Eqs.~\eqref{eq_vardiff_supmat}--\eqref{S_M}]
\begin{align}
{\rm Cov}(\hat X^a,\hat X^b)=&-\frac{N_c}{2}\sum_{\bs d}d^ad^b\,\langle\delta\hat n_{\bs 0}\delta\hat n_{\bs d}\rangle = N_c \, M_{ab} = N_c \, \bar g_{ab}. \label{eq_cov_metric}
\end{align}
We note that the gradient expansion of Eq.~\eqref{S_M} is exact in this special case. Altogether, we obtain the key result
\begin{equation}
\frac{\partial P^a_R}{\partial\kappa^b}=2\,\bar g_{ab} ,
\end{equation}
which is the right column of Eq.~\eqref{eq_key} in the main text. Finally, it is insightful to expand the covariance in terms of the excited states,
\begin{equation}
{\rm Cov}(\hat X^a,\hat X^b)\!=\!{\rm Re}\sum_{n\neq0}\langle0\vert\hat X^a\vert n\rangle\langle n\vert\hat X^b\vert0\rangle .
\end{equation}
Doing so, one realizes that  the non-Hermitian polarization response in Eq.~\eqref{sp_eq_polar} corresponds to the unweighted sum over excited states discussed in Sec.~III.

\subsubsection*{Local density response} We now consider the particle density operator, $\hat O\!=\!\hat n_{\bs r}$ in Eq.~\eqref{eq_cov}. The first-order change of the density in the bulk then reads 
\begin{equation}
\delta\langle\hat n_{\bs r}\rangle_R=2\lambda\,{\rm Cov}(\hat n_{\bs r},\hat N_w)=2\lambda\sum_{\bs d}w(\bs r+\bs d)\,\langle\delta\hat n_{\bs 0}\delta\hat n_{\bs d}\rangle .
\end{equation}
Since only $\vert\bs d\vert\!\lesssim\!\xi$ contributes, we expand the slowly varying weight, $w(\bs r+\bs d)\!=\!w(\bs r)+d^a\partial_aw+\frac12d^ad^b\partial_a\partial_bw+\dots$ The zeroth-order term vanishes according to the property (P2), the first-order term by (P1), and the second-order term is set by the second moment, $\sum_{\bs d}d^ad^b\langle\delta\hat n_{\bs 0}\delta\hat n_{\bs d}\rangle\!=\!-2M_{ab}$. Using the definition of the imaginary gauge field, $\lambda\partial_a\partial_bw\!=\!\partial_a\kappa^b$, and the identity $M_{ab}\!=\!\bar g_{ab}$ derived above, one obtains
\begin{equation}
\delta\langle\hat n_{\bs r}\rangle_R\simeq-2\lambda M_{ab}\,\partial_a\partial_bw=-2\bar g_{ab}\,\partial_a\kappa^b ,
\end{equation}
up to corrections of relative order $(\xi/\sigma)^2$. This result is Eq.~\eqref{eq_dens} and the right column of Eq.~\eqref{eq_localpair} in the main text.

Equivalently, $\delta\langle\hat n_{\bs r}\rangle_R\!=\!-\partial_a\delta P^a_R$, with $\delta P^a_R(\bs r)\!=\!2\bar g_{ab}\kappa^b(\bs r)$: the polarization response holds locally, and the density response above then directly follows from it by charge conservation, as for real gauge fields (Sec.~I). For an anisotropic metric, one explicitly has
\begin{equation}
\delta\langle\hat n_{\bs r}\rangle_R=-2\big[\bar g_{xx}\partial_x\kappa^x+\bar g_{yy}\partial_y\kappa^y+\bar g_{xy}(\partial_x\kappa^y+\partial_y\kappa^x)\big] .
\end{equation}


\section*{VII. The Qi-Wu-Zhang model and its quantum geometry}
\phantomsection\label{SM_secVII}

\subsubsection*{Model} We use the Qi-Wu-Zhang (QWZ) model~\cite{Qi_2006}, with two orbitals per site of the square lattice:
\begin{equation}
\hat H=\sum_{\bs r}\Big[m\,\hat c^\dagger_{\bs r}\sigma_z\hat c_{\bs r}+\big(\hat c^\dagger_{\bs r+\hat{\bs x}}T_x\hat c_{\bs r}+\hat c^\dagger_{\bs r+\hat{\bs y}}T_y\hat c_{\bs r}+{\rm h.c.}\big)\Big] ,\qquad T_x=\frac{\sigma_z-i\sigma_x}{2} ,\qquad T_y=\frac{\sigma_z-i\sigma_y}{2} ,
\end{equation}
where $\hat c_{\bs r}$ is the two-component spinor of site $\bs r$. 

In momentum space, $H(\bs k)\!=\!\sin k_x\,\sigma_x+\sin k_y\,\sigma_y+(m+\cos k_x+\cos k_y)\,\sigma_z$, with two bands $\pm\vert\bs h(\bs k)\vert$, $\bs h\!=\!(\sin k_x,\sin k_y,m+\cos k_x+\cos k_y)$. For $0\!<\!\vert m\vert\!<\!2$, the bands carry Chern numbers $\pm1$. In our numerics, we take $m\!=\!1$, for which the gap is $\Delta\!=\!2$. 

The fourfold rotation symmetry imposes an isotropic integrated metric, $\bar g_{xx}\!=\!\bar g_{yy}$ and $\bar g_{xy}\!=\!0$. The integrated metric of the lower band is computed numerically using $g_{ab}\!=\!\frac12{\rm tr}(\partial_a\mathcal P\,\partial_b\mathcal P)$, combined with the two-band expression $\mathcal P\!=\!\frac12(1-\hat{\bs h}\cdot\bs\sigma)$. In our setting, we obtain the numerical values $\bar g_{xx}\!=\!0.1134$, i.e.~$\pi\,{\rm tr}\,\bar g\!=\!0.7126$, which sets the dashed line of Fig.~\ref{fig_static} in the main text. In our simulations, time is expressed in units of $\hbar/t_{\rm hop}$, where $t_{\rm hop}$ is the energy unit of $H(\bs k)$.


\section*{VIII. Preparation of the right ground state and adiabatic currents}
\phantomsection\label{SM_secVIII}

\subsubsection*{Non-Hermitian linear response}

Let $\hat H(t)\!=\!\hat H+\hat V(t)$, with $\hat V(t)\!=\!-if(t)\hat A$ and $\hat A$ Hermitian; we set $f(0)\!=\!0$, and $\vert\psi(0)\rangle\!=\!\vert\Psi_0\rangle$. In the interaction picture, $\hat A(t)\!=\!e^{i\hat Ht}\hat Ae^{-i\hat Ht}$, and, to first order,
\begin{equation}
\vert\psi_I(t)\rangle=\Big(1-i\int_0^t{\rm d}t'\,\hat V_I(t')\Big)\vert\Psi_0\rangle=\Big(1-\int_0^t{\rm d}t'f(t')\hat A(t')\Big)\vert\Psi_0\rangle .
\end{equation}
For a Hermitian observable $\hat B$, we thus obtain the expectation value
\begin{equation}
\langle\psi_I\vert\hat B(t)\vert\psi_I\rangle=\langle\hat B\rangle-\int_0^t{\rm d}t'f(t')\langle\{\hat B(t),\hat A(t')\}\rangle ,\qquad\langle\psi_I\vert\psi_I\rangle=1-2\int_0^t{\rm d}t'f(t')\langle\hat A\rangle .
\end{equation}
The right-state average of Eq.~\eqref{eq_right} applied to the evolved state then reads
\begin{equation}
\langle\hat B(t)\rangle_R\equiv\frac{\langle\psi(t)\vert\hat B\vert\psi(t)\rangle}{\langle\psi(t)\vert\psi(t)\rangle}=\frac{\langle\psi_I(t)\vert\hat B(t)\vert\psi_I(t)\rangle}{\langle\psi_I(t)\vert\psi_I(t)\rangle} ,
\end{equation}
and we denote its changes by $\delta\langle\hat B(t)\rangle_R\!=\!\langle\hat B(t)\rangle_R-\langle\hat B\rangle$. Expanding the ratio to first order, and using $\langle\Psi_0\vert\hat B(t)\vert\Psi_0\rangle\!=\!\langle\hat B\rangle$ and $\langle\Psi_0\vert\hat A(t')\vert\Psi_0\rangle\!=\!\langle\hat A\rangle$, since $\vert\Psi_0\rangle$ is an eigenstate of $\hat H$, one obtains~\cite{Geier_2022}
\begin{equation}
\delta\langle\hat B(t)\rangle_R=-\int_0^t{\rm d}t'\,f(t')\,\big\langle\{\hat B(t),\hat A(t')\}\big\rangle_c ,\qquad\big\langle\{\hat X,\hat Y\}\big\rangle_c\equiv\big\langle\{\hat X,\hat Y\}\big\rangle-2\langle\hat X\rangle\langle\hat Y\rangle=\big\langle\{\delta\hat X,\delta\hat Y\}\big\rangle ,\label{S_NHLR}
\end{equation}
where $\{\cdot,\cdot\}$ is the anticommutator, $\delta\hat X\!=\!\hat X-\langle\hat X\rangle$, and all averages without subscript are taken in $\vert\Psi_0\rangle$. Compared with Hermitian linear response, the commutator is replaced by an anticommutator. Also, we point out that the connected part $\langle \cdot \rangle_c$ originates from the change of the norm over time evolution.


\subsubsection*{Minimal coupling to the imaginary gauge field} 

Expanding the perturbed (non-Hermitian) Hamiltonian $\hat H_\lambda$ in Eq.~\eqref{eq_sim} to first order in $\lambda$ yields
\begin{equation}
\hat H_\lambda\simeq\hat H+i\lambda\hat J_w ,\qquad\hat J_w=i[\hat H,\hat N_w]=\frac{{\rm d}\hat N_w}{{\rm d}t} ,\label{S_Hlin}
\end{equation}
where $\hat J_w$ is the current that modifies the quantity $\hat N_w$. From the Hamiltonian in Eq.~\eqref{S_H}, the commutator yields
\begin{equation}
\hat J_w=\sum_{\langle\bs r\bs r'\rangle}\big[w(\bs r')-w(\bs r)\big]\,\hat j_{\bs r\to\bs r'} ,
\end{equation}
where we introduced the particle current on the bond $(\bs r\to\bs r')$,
\begin{equation}
\hat j_{\bs r\to\bs r'}=-i\big(t_{\bs r'\bs r}\,\hat c^\dagger_{\bs r'}\hat c_{\bs r}-t_{\bs r\bs r'}\,\hat c^\dagger_{\bs r}\hat c_{\bs r'}\big)=-\hat j_{\bs r'\to\bs r} .\label{S_bond}
\end{equation}

\subsubsection*{Derivation of Eq.~(15) in the main text} In the present case, the non-Hermitian perturbing field is given by $\hat V(t)\!=\!i\lambda(t)\hat J_w$, and we consider the observable $\hat B\!=\!\hat N_w$. Since $\hat J_w(t)\!=\!{\rm d}\hat N_w(t)/{\rm d}t$, an integration by parts with $\lambda(0)\!=\!0$ in Eq.~\eqref{S_NHLR} gives
\begin{equation}
\delta\langle\hat N_w(t)\rangle_R=\lambda(t)\,\big\langle\{\hat N_w,\hat N_w\}\big\rangle_c-\int_0^t{\rm d}t'\,\dot\lambda(t')\,\big\langle\{\hat N_w(t),\hat N_w(t')\}\big\rangle_c .
\end{equation}
Inserting $\sum_n\vert n\rangle\langle n\vert$ in the correlator, the connected part removes the $n\!=\!0$ contribution, and one obtains
\begin{equation}
\big\langle\{\hat N_w(t),\hat N_w(t')\}\big\rangle_c=2\sum_{n\neq0}\vert\langle n\vert\hat N_w\vert0\rangle\vert^2\cos[\omega_n(t-t')] .
\end{equation}
At equal times, this yields $\langle\{\hat N_w,\hat N_w\}\rangle_c\!=\!2\,{\rm Var}(\hat N_w)$. Overall, one obtains the result displayed in Eq.~\eqref{eq_ramp} in the main text,
\begin{equation}
\delta\langle\hat N_w(t)\rangle_R=2\lambda(t)\,{\rm Var}(\hat N_w)-2\sum_{n\neq0}\vert\langle n\vert\hat N_w\vert0\rangle\vert^2\int_0^t{\rm d}t'\,\dot\lambda(t')\cos[\omega_n(t-t')] . \label{eq_15_supmat}
\end{equation}
The first term is the adiabatic response at the instantaneous value $\lambda(t)$, while the second describes the excitations created by the switch-on.

\subsubsection*{Sudden switch-on and ramps} For a sudden switch-on, $\dot\lambda (t)\!=\!\lambda_0\delta(t)$, and Eq.~\eqref{eq_15_supmat} yields 
\begin{equation}
\delta\langle\hat N_w(t)\rangle_R/\lambda_0\!=\!2{\rm Var}(\hat N_w)-2\sum_{n\neq0}\vert\langle n\vert\hat N_w\vert0\rangle\vert^2\cos\omega_nt .
\end{equation}
The response oscillates around the mean value $2{\rm Var}(\hat N_w)$, which can thus be extracted upon averaging over time. 

For a slow ramp that ends at time $T$, the long-time response at time $t\!\ge\!T$ is
\begin{equation}
\frac{\delta\langle\hat N_w(t)\rangle_R}{\lambda_0}-2\,{\rm Var}(\hat N_w)=-2\sum_{n\neq0}\vert\langle n\vert\hat N_w\vert0\rangle\vert^2\,{\rm Re}\big[e^{-i\omega_nt}\Lambda(\omega_n)\big] ,\qquad\Lambda(\omega)=\frac1{\lambda_0}\int_0^T{\rm d}t'\,\dot\lambda(t')\,e^{i\omega t'} .
\end{equation}
It is thus set by the Fourier transform of $\dot\lambda$ at the excitation energies. For a ramp of the form $\lambda\!=\!\lambda_0\sin^2(\pi t/2T)$,
\begin{equation}
\vert\Lambda(\omega)\vert=\frac{(\pi/T)^2\,\vert\cos(\omega T/2)\vert}{\vert\omega^2-(\pi/T)^2\vert}\ \xrightarrow{\ \omega T\gg1\ }\ \Big(\frac\pi{\omega T}\Big)^2\vert\cos(\omega T/2)\vert ,
\end{equation}
so that all transitions ($\omega_n\!\ge\!\Delta$) are suppressed for $T\!\gg\!1/\Delta$. In this limit, the state simply follows the instantaneous right ground state, and one reaches the desired quantum-geometric response
\begin{equation}
\frac{\delta\langle\hat N_w(t)\rangle_R}{\lambda_0} \xrightarrow{\ T\gg1 /\Delta\ }\  2\,{\rm Var}(\hat N_w).
\end{equation}
Excitations below the bulk gap involve edge states, which have a negligible overlap with a window in the bulk, so that the chiral edge modes do not limit adiabaticity.

\subsubsection*{Continuity under the non-Hermitian evolution and the adiabatic current} Consider the Schr\"odinger equation $i\partial_t\vert\psi\rangle\!=\!\hat H_\lambda\vert\psi\rangle$, with the non-Hermitian Hamiltonian $\hat H_\lambda\!\simeq\!\hat H+i\lambda\hat J_w$ and $\lambda\!=\!\lambda(t)$. The expectation value of an observable $\hat O$ and the norm of the state then evolve according to
\begin{equation}
\frac{{\rm d}}{{\rm d}t}\langle\psi\vert\hat O\vert\psi\rangle=i\langle\psi\vert[\hat H,\hat O]\vert\psi\rangle+\lambda\langle\psi\vert\{\hat J_w,\hat O\}\vert\psi\rangle ,\qquad\frac{{\rm d}}{{\rm d}t}\langle\psi\vert\psi\rangle=2\lambda\langle\psi\vert\hat J_w\vert\psi\rangle .
\end{equation}
Combining these results, one finds that the right-state average $\langle\hat O\rangle_R\!=\!\langle\psi\vert\hat O\vert\psi\rangle/\langle\psi\vert\psi\rangle$ evolves according to
\begin{equation}
\frac{{\rm d}}{{\rm d}t}\langle\hat O\rangle_R=i\langle[\hat H,\hat O]\rangle_R+\lambda\big(\langle\{\hat J_w,\hat O\}\rangle_R-2\langle\hat J_w\rangle_R\langle\hat O\rangle_R\big)=i\langle[\hat H,\hat O]\rangle_R+\lambda\langle\{\hat J_w,\hat O\}\rangle_{R,c} . \label{supmat_av_evolve}
\end{equation}
Here, the connected part is taken in the evolved state; again, it originates from the change of the norm, as in Eq.~\eqref{S_NHLR}. 

Let us now consider the observable $\hat O\!=\!\hat N_w$. In this case, Eq.~\eqref{supmat_av_evolve} yields
\begin{equation}
\frac{{\rm d}\langle\hat N_w\rangle_R}{{\rm d}t}=\langle\hat J_w\rangle_R+\lambda\,\big\langle\{\hat J_w,\hat N_w\}\big\rangle_{R,c} .\label{eq_cont}
\end{equation}
The first term is the change produced by the particle currents. The second term has no Hermitian counterpart:~it comes from the non-unitary part of the evolution. However, its effect vanishes at first order in $\lambda$~\cite{Geier_2022}.

Along an adiabatic ramp, the state follows the instantaneous right ground state, $e^{\lambda(t)\hat N_w}\vert\Psi_0\rangle$. According to Eq.~\eqref{eq_window}, $\langle\hat N_w\rangle_R(t)\!=\!\langle\hat N_w\rangle+2\lambda(t)\,{\rm Var}(\hat N_w)$ such that Eq.~\eqref{eq_cont} gives, to first order in $\lambda$,
\begin{equation}
\langle\hat J_w\rangle_R=2\,{\rm Var}(\hat N_w)\,\dot\lambda .
\end{equation}

Considering a uniform gauge field along $b$ and the observable $\hat O\!=\!\hat X^a$, the same steps yield a relation between the adiabatic current and the quantum metric,
\begin{equation}
j^a=\frac{\langle\hat J^a\rangle_R}{N_c}=2\,\bar g_{ab}\,\dot\kappa^b .\label{eq_jim}
\end{equation}
Here, we used ${\rm d}\langle\hat X^a\rangle_R/{\rm d}t\!=\!\langle\hat J^a\rangle_R+O(\lambda^2)$, $\langle\hat X^a\rangle_R(t)\!=\!\langle\hat X^a\rangle+2\lambda(t)\,{\rm Cov}(\hat X^a,\hat X^b)$ and the relation in Eq.~\eqref{eq_cov_metric}. 

The current response in Eq.~\eqref{eq_jim} is the adiabatic counterpart of Eq.~\eqref{eq_key}:~the static response is built up by particles flowing through the bulk. This is the non-Hermitian counterpart of the Hall response, $j^a\!=\!\bar\Omega_{ab}\dot A^b$, which underlies both the polarization and the St\v{r}eda responses (Sec.~I).

\section*{IX. Unified linear-response framework for real and imaginary vector potentials}
\phantomsection\label{SM_secIX}

We consider the Hamiltonian in Eq.~\eqref{S_H} coupled to real or imaginary gauge fields through Peierls phase factors. Expanding these Peierls factors to first order, and introducing the bond currents defined in Eq.~\eqref{S_bond}, one obtains
\begin{equation}
\hat H_{\bs A}\simeq\hat H+\sum_{\langle\bs r\bs r'\rangle}iA_{\bs r'\bs r}\,(i\hat j_{\bs r\to\bs r'})=\hat H-\hat K_{\bs A} ,\qquad\hat H_{\bs\kappa}\simeq\hat H+\sum_{\langle\bs r\bs r'\rangle}\kappa_{\bs r'\bs r}\,(i\hat j_{\bs r\to\bs r'})=\hat H+i\hat K_{\bs\kappa} ,
\end{equation}
with $\hat K_{\bs v}\!=\!\sum_{\langle\bs r\bs r'\rangle}v_{\bs r'\bs r}\,\hat j_{\bs r\to\bs r'}$ Hermitian and $v_{\bs r'\bs r}\!=\!\int_{\bs r}^{\bs r'}\bs v\cdot{\rm d}\bs l$. This is the expression displayed in Eq.~\eqref{eq_coupling} in the main text:~the two couplings simply differ by a factor $i$, for any $\bs A$ and $\bs\kappa$. For a uniform gauge field along $b$, $v_{\bs r'\bs r}\!=\!v^b(x'^b-x^b)$, so that $\hat K_{\bs v}\!=\!v^b\hat J^b$, with the total current $\hat J^b\!=\!i[\hat H,\hat X^b]$; for $\bs\kappa\!=\!\lambda\bs\nabla w$, $\hat K_{\bs\kappa}\!=\!\lambda\hat J_w$, which was already presented in Eq.~\eqref{S_Hlin}.

In the following, we will use the standard relation between current and position matrix elements:~using $\hat J^a\!=\!i[\hat H,\hat X^a]$, one obtains the useful relation
\begin{equation}
\langle n\vert\hat J^b\vert0\rangle=i\omega_n\langle n\vert\hat X^b\vert0\rangle . \label{S_matel}
\end{equation}
For a periodic system, $\hat X^a$ is ill defined, but its matrix elements between different eigenstates are defined through this relation.

\subsubsection*{Polarization responses: Eqs.~(17) and (18)} We now apply Eq.~\eqref{eq_pertR} with $\hat O\!=\!\hat X^a$ and $\hat V\!=\!i\kappa^b\hat J^b$ or $\hat V\!=\!-A^b\hat J^b$. Importantly, the factor $\omega_n$ of the current matrix element in Eq.~\eqref{S_matel} cancels the energy denominator in Eqs.~\eqref{eq_pertR}-\eqref{eq_pertR_bis}. Dividing by $N_c$, the number of unit cells, one obtains
\begin{align}
\frac{\partial P^a_R}{\partial\kappa^b}&=\frac2{N_c}\,{\rm Re}\sum_{n\neq0}\frac{\langle0\vert\hat J^a\vert n\rangle\langle n\vert\hat J^b\vert0\rangle}{\omega_n^2}=\frac2{N_c}\,{\rm Re}\sum_{n\neq0}\langle0\vert\hat X^a\vert n\rangle\langle n\vert\hat X^b\vert0\rangle ,\label{eq_LRim}\\
\frac{\partial P^a}{\partial A^b}&=-\frac2{N_c}\,{\rm Im}\sum_{n\neq0}\frac{\langle0\vert\hat J^a\vert n\rangle\langle n\vert\hat J^b\vert0\rangle}{\omega_n^2}=-\frac2{N_c}\,{\rm Im}\sum_{n\neq0}\langle0\vert\hat X^a\vert n\rangle\langle n\vert\hat X^b\vert0\rangle .\label{eq_LRre}
\end{align}
The real and imaginary fields thus select the imaginary and real parts of the same current-current correlation function. For a filled band, the sum is the integrated quantum geometric tensor~\cite{Souza_2000,Ozawa_2019},
\begin{equation}
\bar Q_{ab}=\frac1{N_c}\sum_{n\neq0}\langle0\vert\hat X^a\vert n\rangle\langle n\vert\hat X^b\vert0\rangle=\int_{\BZ}\frac{{\rm d}^2k}{(2\pi)^2}\,\langle\partial_au\vert(1-\mathcal P)\vert\partial_bu\rangle=\bar g_{ab}-\frac i2\,\bar\Omega_{ab} ,
\end{equation}
which is Eq.~\eqref{eq_QGT}; its real part also follows from Sec.~V, ${\rm Re}\,\bar Q_{ab}\!=\!{\rm Cov}(\hat X^a,\hat X^b)/N_c\!=\!\bar g_{ab}$. Equations~\eqref{eq_LRim} and \eqref{eq_LRre} then give
\begin{equation}
\frac{\partial P^a}{\partial A^b}=-2\,{\rm Im}\,\bar Q_{ab}=\bar\Omega_{ab} ,\qquad\frac{\partial P^a_R}{\partial\kappa^b}=2\,{\rm Re}\,\bar Q_{ab}=2\bar g_{ab} ,
\end{equation}
which is Eq.~\eqref{eq_ReIm}, i.e.~Eq.~\eqref{eq_key}. The real field reproduces the Laughlin-pump response of Sec.~I, and the imaginary field the result of Sec.~VI, without using the similarity transformation.

\subsubsection*{Optical conductivity: Eq.~(19)} 

Let us consider a uniform electric field $\bs E(t)\!=\!\bs E\cos\omega t$, which is applied through the gauge field $\bs A(t)\!=\!-(\bs E/\omega)\sin\omega t$. The coupling is $-A^b(t)\hat J^b$, which we rewrite as 
\begin{equation}
\hat Ve^{-i\omega t}+{\rm h.c.},  \qquad \hat V\!=\!-E^b\hat J^b/(2i\omega).
\end{equation}
 Fermi's golden rule then gives the absorbed power upon this time-dependent perturbation,
 \begin{equation}
 \mathsf{P}\!=\!\frac\pi{2\omega}\sum_{n\neq0}\vert\langle n\vert E^b\hat J^b\vert0\rangle\vert^2\delta(\omega-\omega_n).
 \end{equation}
The identification with $ \mathsf{P}\!=\!\frac{N_c}2E^aE^b\,{\rm Re}\,\sigma_{ab}(\omega)$ gives the absorptive part of the Kubo formula~\cite{Bermond_2026},
\begin{equation}
{\rm Re}\,\sigma_{ab}(\omega)=\frac\pi{N_c\omega}\sum_{n\neq0}{\rm Re}\big[\langle0\vert\hat J^a\vert n\rangle\langle n\vert\hat J^b\vert0\rangle\big]\,\delta(\omega-\omega_n) .
\end{equation}
Dividing by $\omega$ and integrating over frequency reproduces the first form of Eq.~\eqref{eq_LRim}:
\begin{equation}
\frac{\partial P^a_R}{\partial\kappa^b}=\frac2\pi\int_0^\infty{\rm d}\omega\,\frac{{\rm Re}\,\sigma_{ab}(\omega)}{\omega} ,
\end{equation}
which is Eq.~\eqref{eq_optical} in the main text. Equating the two forms of Eq.~\eqref{eq_LRim} is the sum rule of Souza, Wilkens and Martin~\cite{Souza_2000}, $\frac1\pi\int_0^\infty{\rm d}\omega\,{\rm Re}\,\sigma_{ab}(\omega)/\omega\!=\!\bar g_{ab}$. For the real field, the same steps give the dc Hall conductivity, $\partial P^a/\partial A^b\!=\!-\sigma_{ab}$.

\subsubsection*{Slowly varying fields: local response} The coupling of Eq.~\eqref{eq_coupling} holds for any $\bs\kappa$. We now use this observation to show that the local St\v{r}eda-type response is valid for any slowly varying gauge field. To do so, we consider an observable $\hat N_f\!=\!\sum_{\bs r}f(\bs r)\hat n_{\bs r}$, with $f$ some smooth test function vanishing near the edges. The corresponding current, $\hat J_f\!=\!i[\hat H,\hat N_f]$, satisfies $\langle0\vert\hat J_f\vert n\rangle\!=\!-i\omega_n\langle0\vert\hat N_f\vert n\rangle$, and Eq.~\eqref{eq_pertR} yields
\begin{equation}
\delta\langle\hat N_f\rangle_R=2\,{\rm Re}\sum_{n\neq0}\frac{\langle0\vert\hat J_f\vert n\rangle\langle n\vert\hat K_{\bs\kappa}\vert0\rangle}{\omega_n^2} ,\qquad\delta\langle\hat N_f\rangle=-2\,{\rm Im}\sum_{n\neq0}\frac{\langle0\vert\hat J_f\vert n\rangle\langle n\vert\hat K_{\bs A}\vert0\rangle}{\omega_n^2} ,\label{S_im}
\end{equation}
for the imaginary and real fields, respectively. 

For fields that vary slowly on the lattice scale, the coupling is local:~defining the current density $\hat j^a(\bs r)\!=\!\sum_{\bs d}d^a\hat j_{\bs r\to\bs r+\bs d}$, and approximating the gauge field $\kappa_{\bs r+\bs d,\bs r}\!\simeq\!d^b\kappa^b(\bs r)$, one has $\hat J_f\!\simeq\!\sum_{\bs r}\partial_af(\bs r)\hat j^a(\bs r)$ and $\hat K_{\bs\kappa}\!\simeq\!\sum_{\bs r}\kappa^b(\bs r)\hat j^b(\bs r)$. Using this local description, the expression in Eq.~\eqref{S_im} becomes
\begin{equation}
\delta\langle\hat N_f\rangle_R=\sum_{\bs r,\bs r'}\partial_af(\bs r)\,\Pi_{ab}(\bs r,\bs r')\,\kappa^b(\bs r') ,\qquad\Pi_{ab}(\bs r,\bs r')=2\,{\rm Re}\sum_{n\neq0}\frac{\langle0\vert\hat j^a(\bs r)\vert n\rangle\langle n\vert\hat j^b(\bs r')\vert0\rangle}{\omega_n^2} .
\end{equation}

Then, we note that the response is local on the scale of the correlation length $\xi$: in an insulator, $\Pi_{ab}(\bs r,\bs r')$ decays beyond the correlation length~\cite{Niu_1985}, and, for fields varying on a scale $\sigma\!\gg\!\xi$, $\kappa^b(\bs r')\!\simeq\!\kappa^b(\bs r)$ inside the sum, so that $\delta\langle\hat N_f\rangle_R\!\simeq\!\bar\Pi_{ab}\sum_{\bs r}\partial_af\,\kappa^b$, with $\bar\Pi_{ab}\!=\!\sum_{\bs r'}\Pi_{ab}(\bs r,\bs r')$ independent of $\bs r$ in the bulk. The uniform case, $f\!=\!x^a$ and $\bs\kappa\!=\!\lambda\hat{\bs e}_b$, for which the double sum is exact, fixes $\bar\Pi_{ab}\!=\!2\bar g_{ab}$ by Eq.~\eqref{eq_LRim}. Integrating by parts,
\begin{equation}
\delta\langle\hat N_f\rangle_R\simeq2\bar g_{ab}\int{\rm d}^2r\,\partial_af\,\kappa^b=-2\bar g_{ab}\int{\rm d}^2r\,f\,\partial_a\kappa^b ,
\end{equation}
for every function $f$. Hence, we recover $\delta\langle\hat n_{\bs r}\rangle_R\!=\!-2\bar g_{ab}\partial_a\kappa^b(\bs r)$, Eq.~\eqref{eq_localpair} in the main text, for any slowly varying $\bs\kappa$. Since $\bar g_{ab}$ is symmetric, only the symmetric part of $\partial_a\kappa^b$ contributes, i.e.~the non-Hermitian response is not sensitive to the curl of $\bs\kappa$. 

For the real field, the same steps, starting from the second expression in Eq.~\eqref{S_im}, replace $2\bar g_{ab}$ by $\bar\Omega_{ab}$, that is, the antisymmetric component of the quantum geometric tensor, and give $\delta n\!=\!-\bar\Omega_{ab}\partial_aA^b\!=\!\frac C{2\pi}B$, the local St\v{r}eda formula of Sec.~I. In this Hermitian case, only the curl of $\bs A$ contributes to the response.

\newpage

\section*{Summary} Real and imaginary vector potentials thus probe the two parts of the quantum geometric tensor, as we summarize in the following Table:
\begin{center}
\renewcommand{\arraystretch}{1.6}
\begin{tabular}{l@{\qquad}l@{\qquad}l}
\hline\hline
 & real field $\bs A$ & imaginary field $\bs\kappa$ \\
\hline
part of $\bar Q_{ab}$ & imaginary (Berry curvature) & real (quantum metric) \\
switch-on current & $j^a\!=\!\bar\Omega_{ab}\,\dot A^b$ & $j^a\!=\!2\bar g_{ab}\,\dot\kappa^b$ \\
polarization & $\partial P^a/\partial A^b\!=\!\bar\Omega_{ab}$ & $\partial P^a_R/\partial\kappa^b\!=\!2\bar g_{ab}$ \\
conductivity & $-\sigma_{ab}$ (dc Hall) & $\frac2\pi\int_0^\infty{\rm d}\omega\,{\rm Re}\,\sigma_{ab}/\omega$ \\
density & $\delta n\!=\!-\bar\Omega_{ab}\partial_aA^b$ (St\v{r}eda) & $\delta n_R\!=\!-2\bar g_{ab}\partial_a\kappa^b$ \\
\hline\hline
\end{tabular}
\end{center}

\end{supplementalMaterials}

\end{document}